\documentclass[letterpaper]{article}
\usepackage[preprint]{aaai2027}
\usepackage[hyphens]{url}
\usepackage{graphicx}
\usepackage{natbib}
\usepackage{caption}
\usepackage{booktabs}
\usepackage{amsmath}
\usepackage{amssymb}
\usepackage{tikz}
\usetikzlibrary{arrows.meta,shapes.geometric}
\newcommand{\Raw}{\emph{Raw Transcript}}
\newcommand{\Plain}{\emph{Unstructured}}
\newcommand{\Sym}{\emph{Joint STAR}}
\newcommand{\Asym}{\emph{Type-matched STAR}}
\newcommand{\tags}[1]{\mathrm{tags}(#1)}
\newcommand{\subrule}[1]{\cmidrule{1-#1}}
\newif\ifincludeappendix
\includeappendixtrue

\title{When Does Symbolic Structure Help Retrieval from Meeting Archives?\\
Comparing Evidence Gathering and Precedent Search}
\author{Takumi Yamaguchi, Kazuki Takasan, Daisuke Hashimoto}
\affiliations{
    Woven by Toyota, Inc.\\
    \{takumi.yamaguchi, kazuki.takasan, daisuke.hashimoto\}@woven.toyota
}
\begin{document}
\maketitle

\begin{abstract}
Advances in large language models (LLMs) and retrieval-augmented
generation (RAG) have made grounded question answering widely practical.
In enterprise settings, a natural application is supporting
decision-making over meeting archives. Such archives face two distinct
retrieval needs: gathering broad evidence across meetings, and finding
historical precedents from a current situation and task alone.
Unstructured summaries blend context, actions, and outcomes into one
vector, whereas open entity-relation graphs add extraction and LLM cost
without fixed type boundaries. We study a \emph{Schema-Fixed, Content-Open}
neuro-symbolic episodic memory that structures episodes into
utterance-grounded Situation ($S$), Task ($T$), Action ($A$), and Result
($R$) types, forming the STAR schema, and extracts STAR-typed concept
tags separately from $S$ and $T$ at write time. Across two within-series
dense-retrieval benchmarks on 55 International Computer Science
Institute (ICSI) meetings totaling 1,145 episodes, structuring reveals a
task- and budget-dependent trade-off. For broad evidence gathering,
unstructured summaries achieved the highest criterion recall under dense
retrieval at the largest retrieval budget we tested, whereas BM25 and
hybrid search showed no such advantage. In an exploratory
precedent-retrieval study, combining episode text with concept tags from
STAR's $S$ and $T$ fields achieved the highest Recall@1 in our main
comparison. STAR $S,T$ tags also substantially beat untyped summary tags, and swapping $S,T$ alignments reduced Recall@1.
These results suggest typed schemas best serve queries targeting specific episode parts,
while unstructured text remains a strong default for broad dense evidence
gathering. Finally, we share an enterprise use case and
preliminary expert evaluation on real organizational decision-support
data.
\end{abstract}

\section{Introduction}
Rapid progress in large language models (LLMs), paired with
retrieval-augmented generation (RAG) \citep{lewis2020retrieval}, has
made grounded question answering over external document collections
widely practical. In enterprise settings, a compelling application is
using LLM-based assistants to support decision-making over accumulated
meeting records. Doing so, however, spans two distinct retrieval regimes:
tracing how a decision unfolded requires assembling broad evidence across
meetings, whereas finding a historical precedent requires matching a
current situation and goal before actions or outcomes are known.
Unstructured summaries blend background, proposals, actions, and outcomes
into one vector, letting action and outcome vocabulary obscure a
situation match, whereas open-schema entity-relation graphs add
extraction and LLM costs without enforcing type boundaries
\citep{edge2024graphrag,guo2025lightrag}.

We study a \emph{Schema-Fixed, Content-Open} neuro-symbolic design that
pairs neural extraction and embeddings with explicit symbolic rules
(\emph{Symbolic[Neuro]} in \citealp{kautz2022nesy}). Each meeting
episode is structured into four utterance-grounded types, Situation
($S$), Task ($T$), Action ($A$), and Result ($R$), forming STAR, and the
writer extracts typed concept tags with one-sentence descriptions
separately from $S$ and $T$ at write time. Four symbolic rules govern
unknown outcomes, supporting quotes, typed channel routing, and boolean
evidence evaluation (Section~\ref{sec:tags}).

Rather than assuming fixed schemas always help, we ask: \emph{under
which tasks, routing and fusion rules, and query-compute budgets do STAR
types and typed concept tags help or harm dense retrieval?} Evaluating on two
within-series benchmarks from the International Computer Science
Institute (ICSI) meeting corpus, we find three main patterns:
\begin{enumerate}
\item \textbf{Broad evidence favors unstructured summaries at the largest
dense retrieval budget (Section~\ref{sec:exp1}).} Unguided \Plain{} achieves the
highest criterion recall under dense retrieval (vs.\ \Sym{} at 24K:
nominal $p{=}0.040$, Holm-adjusted $p{=}0.120$), whereas BM25 and hybrid
dense--BM25 show no such advantage and direct tags hurt \Plain{}. Three
diagnostics align with this gap: homogenization, fewer packed episodes,
and secondary-topic loss.
\item \textbf{STAR $S,T$-derived tags aid precedent retrieval
(Section~\ref{sec:exp2}, exploratory).} In our main comparison on
$S,T$-only queries, combining episode text with STAR $S,T$ concept tags
achieves the highest Recall@1 (top-1 complete match), and STAR $S,T$
tags substantially beat untyped \Plain{} tags under raw and split
queries.
\item \textbf{Ablations isolate field distinction, fusion, and tag
descriptions (Sections~\ref{sec:exp2-ablation}, \ref{sec:discussion}).} Swapping $S$ and $T$
causes large drops across modes, while pooling STAR $S,T$ tags retains
accuracy under directional tag-to-tag matching (T2T, Mode~B). Mean
cosine beats reciprocal rank fusion (RRF), and tag descriptions beat
bare names. Section~\ref{sec:discussion} presents an enterprise use case.
\end{enumerate}

\section{Related Work}
\paragraph{Retrieval-augmented generation (RAG) and agent memory.}
GraphRAG builds entity-relation graphs and community summaries
\citep{edge2024graphrag}, RAPTOR builds recursive summary trees
\citep{sarthi2024raptor}, and LightRAG combines graph and vector indexes
\citep{guo2025lightrag}; A-Mem adds contextual notes and tags
\citep{xu2025amem}. Our T2T matching parallels LightRAG/A-Mem
tag-description matching but extracts grounded tags from fixed STAR
$S,T$ slots against matched untyped controls. HippoRAG~2 studies
continual memory \citep{gutierrez2025hipporag2}. GraphRAG-Bench finds
task-dependent structural gains \citep{xiang2025graphragbench}. Our slots relate to
aspect matching in Aspire \citep{mysore2022aspire} and retrieval-unit
granularity in Dense~X \citep{chen2024densex}. HyDE generates and embeds
a hypothetical relevant document \citep{gao2023hyde}, whereas our query
split $(S_q,T_q)$ retains only the stated situation and task.

\paragraph{Structured cases and meeting corpora.}
Case-based reasoning separates problems from solutions
\citep{aamodt1994cbr}. CBR-RAG applies case attributes to legal question
answering \citep{wiratunga2024cbrrag}, SEEM stores structured event
frames linked to source passages \citep{lu2026seem}, and PolyInterview
uses STAR for interview evaluation \citep{wen2026polyinterview}. In the
\emph{Symbolic[Neuro]} taxonomy of \citet{kautz2022nesy}, our design
pairs neural extraction and embeddings with symbolic field typing,
grounding checks, and routing. We evaluate on ICSI meetings
\citep{janin2003icsi} from the QMSum meeting-summarization splits
\citep{zhong2021qmsum}, measuring utterance access under token budgets.
Answer generation remains future work.

\begin{figure}[t]
\centering
\definecolor{trajectoryblue}{HTML}{175E86}
\definecolor{tagamber}{HTML}{EFBD66}
\definecolor{tagborder}{HTML}{81551C}
\begin{tikzpicture}[
  x=1pt,y=0.90pt,font=\small,line width=0.6pt,
  card/.style={rounded corners=3pt,draw=black!45,fill=black!2},
  slot/.style={rounded corners=2pt,draw=black!45,fill=white,minimum width=64pt,minimum height=13.5pt,inner sep=1.2pt,align=left,anchor=west,font=\small},
  stslot/.style={slot,draw=trajectoryblue!80,fill=trajectoryblue!10},
  tagbox/.style={rounded corners=2pt,draw=tagborder!85,fill=tagamber!25,minimum width=46pt,minimum height=15pt,inner sep=1.2pt,align=center,anchor=west,font=\small},
  arr/.style={-{Stealth[length=3.4pt,width=3.6pt]},draw=black!65,line width=.75pt}
]
  \node[card,fill=black!4,minimum width=230pt,minimum height=20pt,align=center] (ep) at (118,146)
    {\textbf{Fixed episode boundary} ($e$, mean 869.9 tok)};

  \draw[card] (2,2) rectangle (102,116);
  \node[font=\small\bfseries] at (52,106) {\Plain{}};
  \node[rounded corners=2pt,draw=black!40,fill=white,minimum width=90pt,minimum height=38pt,align=center,font=\small] (pbox) at (52,75)
    {Single paragraph\\mean 95.0 w\\{\color{black!65}(no type split)}};
  \node[tagbox,minimum width=90pt,minimum height=24pt,anchor=center] (ptag) at (52,25)
    {\textbf{Untyped tags}\\$\tags{P_e}$ (1--4/ep)};
  \draw[arr] (pbox.south) -- (ptag.north);

  \draw[card,draw=trajectoryblue!70,fill=trajectoryblue!3] (107,2) rectangle (236,116);
  \node[font=\small\bfseries] at (171,106) {STAR (1,145 ep)};
  \node[stslot] (ss) at (111,89) {\textbf{S}\;Situation};
  \node[stslot] (tt) at (111,65) {\textbf{T}\;Task};
  \node[slot]   (aa) at (111,45) {\textbf{A}\;Action};
  \node[slot]   (rr) at (111,27) {\textbf{R}\;Result};
  \node[tagbox] (stag) at (186,89) {$\mathbf{S}$ tags\\$\tags{S_e}$};
  \node[tagbox] (ttag) at (186,65) {$\mathbf{T}$ tags\\$\tags{T_e}$};
  \draw[arr] (ss.east) -- (stag.west);
  \draw[arr] (tt.east) -- (ttag.west);
  \node[font=\small,text=black!75,align=center] at (171,10) {Full $S,T,A,R$: 96.3 w};

  \draw[arr] (ep.south -| 52,0) -- node[left,font=\small,inner sep=2pt] {Write} (52,116);
  \draw[arr] (ep.south -| 171,0) -- node[right,font=\small,inner sep=2pt] {Write} (171,116);
\end{tikzpicture}
\caption{Two summaries of each episode $e$ (mean 869.9 tokens):
\Plain{} (95.0 words) and STAR (Situation, Task, Action, Result;
96.3 words, 1,145 nonempty; $R$ is left empty in 61.9\% of generations
when no outcome is observed). Tag sets ($\mathrm{tags}(\cdot)$) pair
names and descriptions with supporting quotes from each nonempty
generated situation or task (mean 1.41/1.24 tags), or from the
unstructured paragraph (2.88).}
\label{fig:construction}
\end{figure}
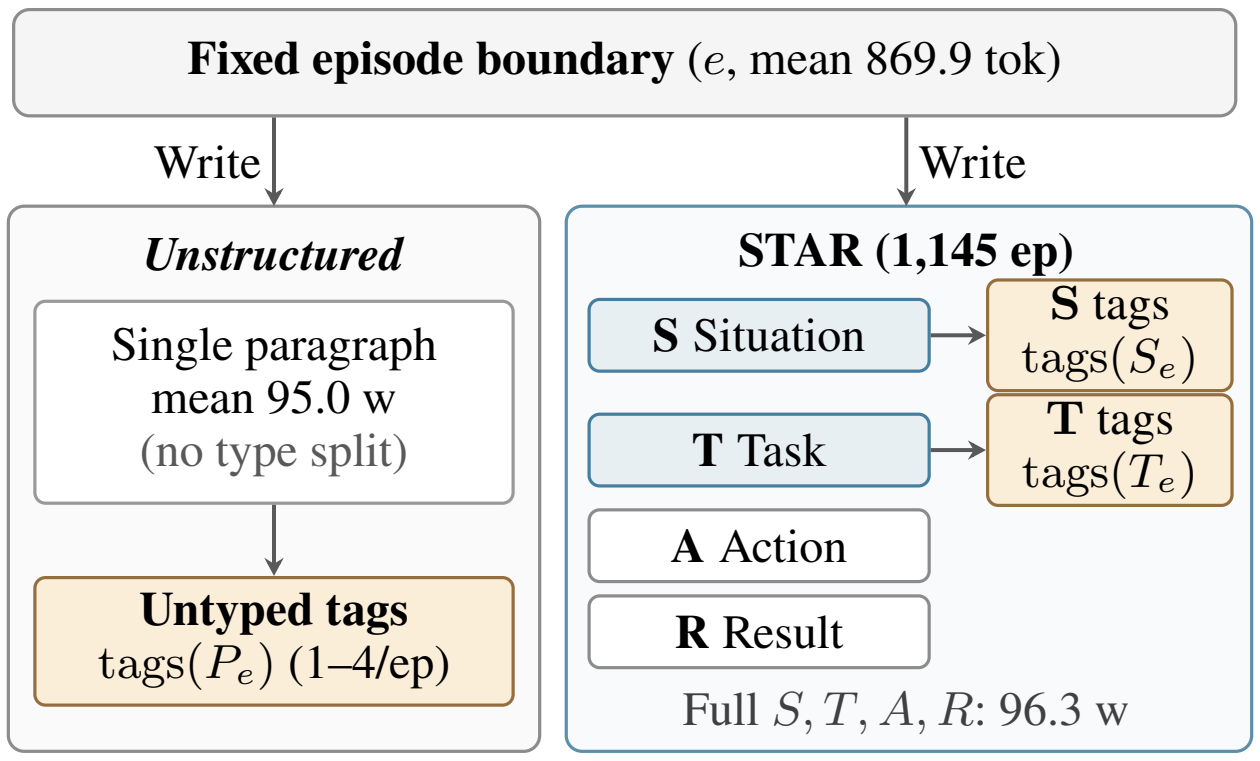

\section{STAR Memory and Concept-Tag Retrieval}
\subsection{Grounded Write-Time Construction}
The unstructured-summary and STAR writers share each episode
$e=(m,U_e)$ in meeting $m$, where $U_e$ lists source utterance
identifiers in order (Figure~\ref{fig:construction}). Each writer reads
the meeting transcript to resolve references, grounds claims inside
$U_e$, and has no access to evaluation queries or gold labels. \Plain{}
produces a single paragraph $P_e$. The STAR memory $M_e$ pairs each field type
with its supporting utterances:
\begin{equation}
 M_e=\bigl((S_e,U_e^S),(T_e,U_e^T),(A_e,U_e^A),(R_e,U_e^R)\bigr),
 \label{eq:star}
\end{equation}
with $U_e^r \subseteq U_e$ for $r\in\{S,T,A,R\}$. $S_e$ records starting
conditions and constraints; $T_e$ states the goal or decision problem;
$A_e$ records actions proposed, agreed, executed, or rejected; and $R_e$
records only explicitly observed or reported outcomes (remaining empty
otherwise). Joining nonempty fields with newlines and no headers yields
the full STAR text $D_e^{\mathrm{STAR}}=S_e\oplus T_e\oplus A_e\oplus R_e$.

\subsection{Typed Concept Tags and Symbolic Constraints}
\label{sec:tags}
A domain-neutral prompt with no access to queries or gold labels
extracts 1--2 concept tags per nonempty $S_e$ or $T_e$ (at most 4 per
episode). Each tag contains a short \texttt{name} (2--6 words), a
transferable one-sentence \texttt{description}, and a
\texttt{support\_quote}. Admission requires the quote to be an exact
substring of the generated field after whitespace normalization (note
that this verifies field grounding, not transcript-level entailment).
The unstructured control extracts 1--4 untyped tags per $P_e$ under the
same admission rule.

\paragraph{Neuro-symbolic division of labor.}
Following the taxonomy of \citet{kautz2022nesy}, neural models supply
open-vocabulary text and embeddings, while our four symbolic rules
constrain admission and routing: (1) prompted epistemic emptiness (leave
$R_e=\emptyset$ unless observed), (2)
deterministic normalized-substring tag admission, (3) same-type matching
in routed configurations ($S$ to $S$, $T$ to $T$), and (4) boolean AND/OR
utterance provenance evaluation.

\subsection{Dense-Only Retrieval Modes and Scoring}
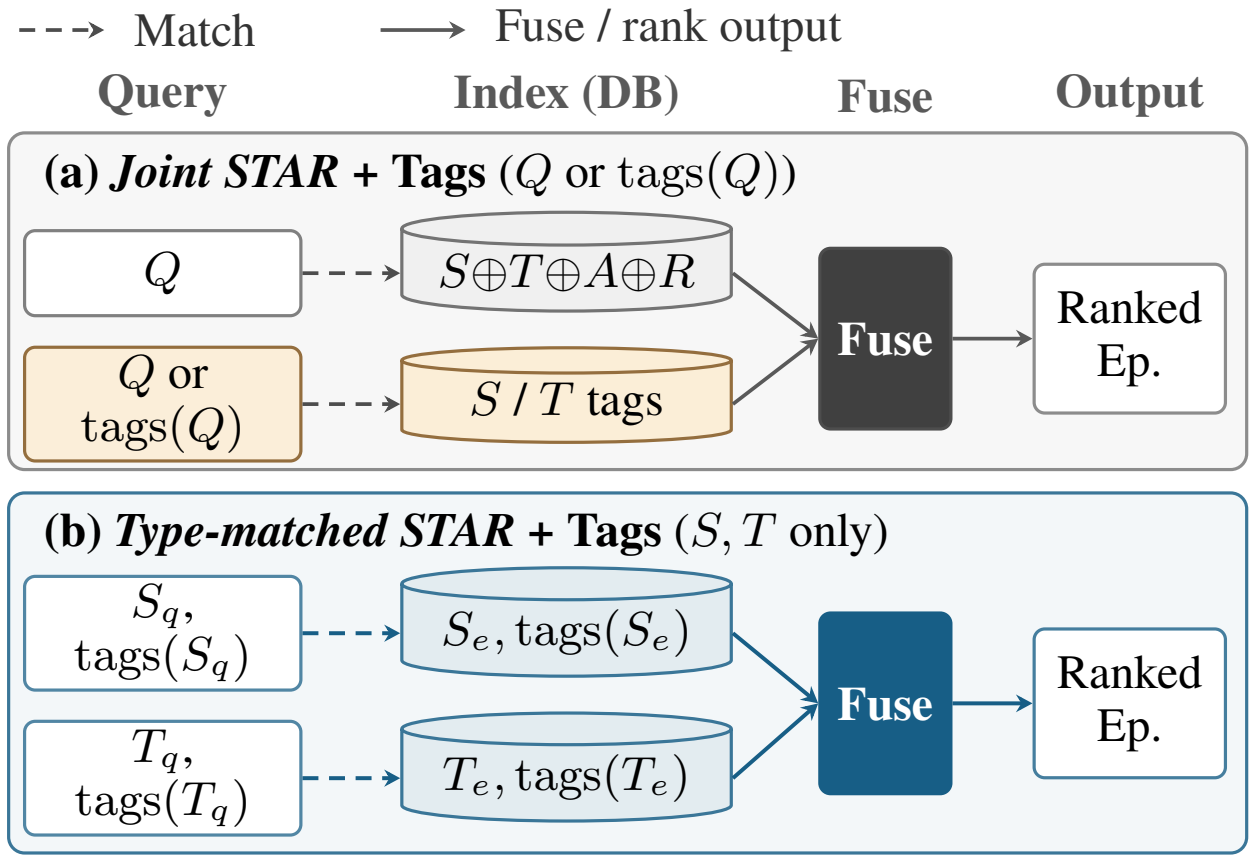
\begin{figure}[t]
\centering
\definecolor{trajectoryblue}{HTML}{175E86}
\definecolor{tagamber}{HTML}{EFBD66}
\definecolor{tagborder}{HTML}{81551C}
\begin{tikzpicture}[
  x=1pt,y=0.88pt,font=\small,line width=0.6pt,
  pill/.style={rounded corners=2pt,draw=black!50,fill=white,minimum height=16pt,inner sep=1.5pt,align=center,font=\small},
  tagpill/.style={pill,draw=tagborder!85,fill=tagamber!25},
  db/.style={cylinder,shape border rotate=90,aspect=0.12,draw=black!55,fill=black!6,minimum width=62pt,minimum height=17pt,inner xsep=1.5pt,inner ysep=1.5pt,align=center,font=\small},
  stdb/.style={db,draw=trajectoryblue!85,fill=trajectoryblue!12},
  tagdb/.style={db,draw=tagborder!85,fill=tagamber!26},
  rankbox/.style={rounded corners=2pt,draw=black!45,fill=white,minimum width=36pt,minimum height=28pt,align=center,font=\small},
  hdr/.style={font=\small\bfseries,text=black!65,inner sep=0.5pt},
  arr/.style={-{Stealth[length=3.1pt,width=3.3pt]},draw=black!65,line width=.7pt},
  bluearr/.style={-{Stealth[length=3.1pt,width=3.3pt]},draw=trajectoryblue,line width=.75pt},
  match/.style={-{Stealth[length=3pt,width=3.2pt]},draw=black!70,line width=.7pt,densely dashed},
  bluematch/.style={-{Stealth[length=3pt,width=3.2pt]},draw=trajectoryblue,line width=.75pt,densely dashed}
]
  \path (0,0) rectangle (236,184);
  \draw[match] (4,178) -- (20,178);
  \node[anchor=west,font=\small,text=black!80] at (22,178) {Match};
  \draw[arr] (72,178) -- (88,178);
  \node[anchor=west,font=\small,text=black!80] at (90,178) {Fuse / rank output};

  \node[hdr] at (31,164) {Query};
  \node[hdr] at (107,164) {Index (DB)};
  \node[hdr] at (167,164) {Fuse};
  \node[hdr] at (213,164) {Output};

  \draw[rounded corners=3pt,draw=black!45,fill=black!3] (2,84) rectangle (235,156);
  \node[anchor=west] at (5,147) {\textbf{(a) \Sym{} + Tags} ($Q$ or $\tags{Q}$)};
  \node[pill,minimum width=52pt] (q1) at (31,126) {$Q$};
  \node[tagpill,minimum width=52pt] (qt1) at (31,98) {$Q$ or\\$\tags{Q}$};
  \node[db] (star) at (107,126) {$S{\oplus}T{\oplus}A{\oplus}R$};
  \node[tagdb] (sut) at (107,98) {$S$ / $T$ tags};
  \node[rounded corners=2pt,draw=black!70,fill=black!75,text=white,minimum width=24pt,minimum height=34pt,align=center,font=\small\bfseries] (cos1) at (167,112) {Fuse};
  \node[rankbox] (r1) at (213,112) {Ranked\\Ep.};
  \draw[match] (q1.east) -- (star.west);
  \draw[match] (qt1.east) -- (sut.west);
  \draw[arr] (star.east) -- (cos1.west);
  \draw[arr] (sut.east) -- (cos1.west);
  \draw[arr] (cos1.east) -- (r1.west);

  \draw[rounded corners=3pt,draw=trajectoryblue!85,fill=trajectoryblue!5] (2,2) rectangle (235,79);
  \node[anchor=west] at (5,70) {\textbf{(b) \Asym{} + Tags} ($S,T$ only)};
  \node[pill,draw=trajectoryblue!75,minimum width=52pt] (sq) at (31,49) {$S_q$,\\$\tags{S_q}$};
  \node[pill,draw=trajectoryblue!75,minimum width=52pt] (tq) at (31,18) {$T_q$,\\$\tags{T_q}$};
  \node[stdb] (sdoc) at (107,49) {$S_e, \tags{S_e}$};
  \node[stdb] (tdoc) at (107,18) {$T_e, \tags{T_e}$};
  \node[rounded corners=2pt,draw=trajectoryblue,fill=trajectoryblue,text=white,minimum width=24pt,minimum height=34pt,align=center,font=\small\bfseries] (cos2) at (167,34) {Fuse};
  \node[rankbox,draw=trajectoryblue!80] (r2) at (213,34) {Ranked\\Ep.};
  \draw[bluematch] (sq.east) -- (sdoc.west);
  \draw[bluematch] (tq.east) -- (tdoc.west);
  \draw[bluearr] (sdoc.east) -- (cos2.west);
  \draw[bluearr] (tdoc.east) -- (cos2.west);
  \draw[bluearr] (cos2.east) -- (r2.west);
\end{tikzpicture}
\caption{Within-series dense search (Bed~270, Bro~424, Bmr~451 episodes).
Dashed arrows score matches; solid arrows fuse scores and return $U_e$.
(a)~Both variants score joined STAR text: raw $Q$ averages separate $S,T$
tag MaxSim (\texttt{3b}, 0 query-time LLM [Q-LLM] stages), while
$\tags{Q}$ scores their union via T2T (\texttt{3f}, 1~stage). (b)~Split
queries match $S$ to $S$ and $T$ to $T$.}
\label{fig:retrieval}
\end{figure}
Each text is mapped to a unit-length (L2-normalized) dense embedding
$\phi(\cdot)$, with each concept tag embedded as
``\texttt{name}: \texttt{description}''. Within-series search breaks
score ties by episode identifier, returns all source utterances $U_e$
even when scoring omits $A$ and $R$, and stops packing before the next
episode would exceed the token budget.

Let $\sigma(x,y)=\langle\phi(x),\phi(y)\rangle$ denote cosine similarity
(defined as 0 when either text is empty).
In scoring equations, $\tags{x}$ contains the name-and-description
vectors for tags extracted from text $x$: $\tags{S_e}$, $\tags{T_e}$, and $\tags{P_e}$ for episode $e$,
and $\tags{Q}$, $\tags{S_q}$, and $\tags{T_q}$ for the full or split query. A query text $q$
scores its closest tag vector in memory set $\tags{d}$ by
$\mathrm{MaxSim}(q,\tags{d})=\max_{v\in\tags{d}}\langle\phi(q),v\rangle$
(zero for an empty set).
For directional tag-to-tag matching (T2T), we adapt token-level MaxSim
\citep{khattab2020colbert} by averaging the best match for each query
tag:
\begin{equation}
 \mathrm{T2T}(\tags{q},\tags{d})=
 \tfrac{1}{|\tags{q}|}\sum_{u\in\tags{q}}
 \max_{v\in\tags{d}}\langle u,v\rangle,
 \label{eq:t2t}
\end{equation}
defined as 0 if either tag set is empty. Because untyped tags form a
single wider pool than tags from an individual type, maxima can shift
score distributions across pool sizes, prompts, or splits without
guaranteeing better gold ranks.

Over the same STAR memory index, we compare \Plain{} (paragraph $P_e$)
with two STAR layouts (Figure~\ref{fig:retrieval}): \Sym{} scores the
full joined text $D_e^{\mathrm{STAR}}$, whereas \Asym{} decomposes $Q$
into self-contained situation and task descriptions $(S_q,T_q)$
(retaining only stated $S,T$ rather than generating a hypothetical
document as in HyDE; \citealp{gao2023hyde}) and matches only $S$ and
$T$. Table~\ref{tab:modes} lists 17 main configurations
(\texttt{1a}--\texttt{3i}) with fixed weights in three blocks:
text only, tags only, and text plus tags. The two blocks with tags use one of two
tag-matching modes. \textbf{Mode~A} matches
query text ($Q$ or LLM-decomposed $(S_q,T_q)$) directly against stored
episode tags via $m(q,\tags{d})=\mathrm{MaxSim}(q,\tags{d})$ without
tagging the query; and \textbf{Mode~B} extracts query tags ($\tags{Q}$
or $\tags{S_q},\tags{T_q}$) via query-time LLM calls and matches them
against stored episode tags via Eq.~\ref{eq:t2t}.

\begin{table*}[t]
\centering
\small
\setlength{\tabcolsep}{2.5pt}
\begin{tabular}{@{}clll@{}}
\toprule
ID & Memory Representation & Query Matching (Mode, Q-LLM) & Scoring Formula \\
\midrule
\multicolumn{4}{@{}l}{\textbf{1. Text-Only}} \\
\texttt{1a} & \Plain{} & Raw $Q$ (---, 0) & $\sigma(Q,P_e)$ \\
\texttt{1b} & \Sym{} & Raw $Q$ (---, 0) & $\sigma(Q,D_e^{\mathrm{STAR}})$ \\
\texttt{1c} & \Asym{} & Split $S_q,T_q$ (---, 1) & $\sigma(S_q,S_e)+\sigma(T_q,T_e)$ \\
\midrule
\multicolumn{4}{@{}l}{\textbf{2. Tags-Only} \emph{(Mode~A: $m(q,d)=\mathrm{MaxSim}(q,\tags{d})$; Mode~B: $\tau(q,d)=\mathrm{T2T}(\tags{q},\tags{d})$, Eq.~\ref{eq:t2t})}} \\
\texttt{2a} & \Plain{} (untyped tags) & Raw $Q \to$ tags (A, 0) & $m(Q,P_e)$ \\
\texttt{2b} & STAR ($S,T$ tags) & Raw $Q \to$ tags (A, 0) & $m(Q,S_e)+m(Q,T_e)$ \\
\texttt{2c} & STAR ($S,T$ tags) & Split $S_q,T_q \to$ tags (A, 1) & $m(S_q,S_e)+m(T_q,T_e)$ \\
\subrule{4}
\texttt{2d} & \Plain{} (untyped tags) & Whole-query T2T (B, 1) & $\tau(Q,P_e)$ \\
\texttt{2e} & STAR ($S,T$ tags) & Split-query T2T (B, 2*) & $\tau(S_q,S_e)+\tau(T_q,T_e)$ \\
\midrule
\multicolumn{4}{@{}l}{\textbf{3. Text + Tags Combined} \emph{(mean cosine fusion; Mode~A direct query-to-tag, Mode~B directional T2T)}} \\
\texttt{3a} & \Plain{} + untyped tags & Raw $Q$ (A, 0) & $\sigma(Q,P_e)+m(Q,P_e)$ \\
\texttt{3b} & \Sym{} + $S,T$ tags & Raw $Q$ (A, 0) & $\sigma(Q,D_e^{\mathrm{STAR}})+\tfrac{1}{2}[m(Q,S_e)+m(Q,T_e)]$ \\
\subrule{4}
\texttt{3c} & \Asym{} + $S,T$ tags & Split $S_q,T_q$ (A, 1) & $\sigma(S_q,S_e)+\sigma(T_q,T_e)+m(S_q,S_e)+m(T_q,T_e)$ \\
\texttt{3d} & \Sym{} + $S,T$ tags & Split $S_q,T_q$ (A, 1) & $\sigma(Q,D_e^{\mathrm{STAR}})+\tfrac{1}{2}[m(S_q,S_e)+m(T_q,T_e)]$ \\
\subrule{4}
\texttt{3e} & \Plain{} + untyped tags & Whole-query T2T (B, 1) & $\sigma(Q,P_e)+\tau(Q,P_e)$ \\
\texttt{3f} & \Sym{} + $S{\cup}T$ tags & Whole-query T2T (B, 1) & $\sigma(Q,D_e^{\mathrm{STAR}})+\mathrm{T2T}(\tags{Q},\tags{S_e}{\cup}\tags{T_e})$ \\
\subrule{4}
\texttt{3g} & \Plain{} + untyped tags & Split-query T2T (B, 2*) & $\sigma(Q,P_e)+\tfrac{1}{2}[\tau(S_q,P_e)+\tau(T_q,P_e)]$ \\
\texttt{3h} & \Sym{} + $S,T$ tags & Split-query T2T (B, 2*) & $\sigma(Q,D_e^{\mathrm{STAR}})+\tfrac{1}{2}[\tau(S_q,S_e)+\tau(T_q,T_e)]$ \\
\texttt{3i} & \Asym{} + $S,T$ tags & Split-query T2T (B, 2*) & $\sigma(S_q,S_e)+\sigma(T_q,T_e)+\tau(S_q,S_e)+\tau(T_q,T_e)$ \\
\bottomrule
\end{tabular}
\caption{Scoring formulas for the 17 main dense-only configurations
(\texttt{1a}--\texttt{3i}; fixed weights, positive constants omitted).
Q-LLM counts query-time LLM stages (0: raw $Q$; 1: split or tag $Q$;
2*: split then parallel-tag $S_q,T_q$, single-call merge untested).}
\label{tab:modes}
\end{table*}

\section{Experimental Setup}
\paragraph{Corpus, models, and token budgets.}
GPT-6.1 Sol segmented 57 ICSI meetings \citep{janin2003icsi} once into
1,199 episodes covering 78.42\% of raw utterances. Provider filtering
and an unrecoverable span error excluded 2 meetings, leaving 55 meetings
and 1,145 episodes across three meeting series (Bed, Bro, Bmr:
270/424/451 episodes; 57-meeting corpus: 301/424/474; mean 869.9 packed
tokens, median 672, range 58--5,941). GPT-6 Astra generated three
independent memory replicates ($r_1,r_2,r_3$) for \Plain{} (2 repair
calls) and STAR (47 repair calls), plus all grounded concept tags.
All embeddings use \texttt{text-embedding-3-large} (3,072 dimensions),
and token packing uses \texttt{cl100k\_base} at 4K, 12K, or 24K token
budgets. We average scores over three memory
replicates per query, then across queries;
Appendix~\ref{app:prompts} summarizes the workflow and prompts.

\paragraph{Write-time and query-time statistics.}
Both writers target 80--120 words (\Plain{} paragraph $P_e$: mean 95.01
words, standard deviation (SD) 8.05, range 26--106). STAR targets 80--120 words across $S$,
$T$, and $A$ with $R$ separate, yielding 1,145 nonempty $D_e^{\mathrm{STAR}}$
summaries per replicate (3,435 total, averaging 96.27 words, SD 17.47,
range 21--161). Across 3,435 generations, $R_e$ stays empty in 2,125
cases (61.86\%), $S_e$ in 34, $T_e$ in 70, and $A_e$ in 7. All 578/578 tag batches (572 document across $r_1$--$r_3$, 6 query)
succeeded on attempt~0 (0 repairs), and all 19,015 tags passed the
substring check (100\%; 18,890 episode, 125 query). Nonempty $S$ and $T$
averaged 1.41 and 1.24 tags (2.62/episode; 16.10/16.60 words), vs.\ 2.88
untyped tags/episode (17.20 words) for \Plain{}. Across 28 Exp.~2
queries, direct tagging (2 batches) yielded 1.89 tags/query (2,744/2,984
in/out tokens); decompose-then-tag yielded 2.57 tags/query using
4,567/4,491 tokens for post-split tagging (4 batches) and 17,441/6,470
end-to-end including 28 decomposition calls (12,874/1,979; one-call
merging untested).

\paragraph{Statistical inference and multiplicity.}
The 44 Exp.~2 variants, including ablations, share the full set of
28 queries (All-28) and reuse query tags across $r_1$--$r_3$. Replicates measure
write-time generation variance only, and we treat the Exp.~2
tag-retrieval analysis as \emph{exploratory}. Primary $p$-values use
nominal two-sided exact question-level sign-flip tests (26 clusters, 2
duplicates in Exp.~2). Descriptive 95\% confidence intervals (CIs) use a 10,000-resample paired percentile bootstrap;
CIs can exclude 0 when exact $p>0.05$. To account for multiplicity, step-down Holm-Bonferroni
adjustment \citep{holm1979} is reported over post-hoc 6-contrast and
8-contrast families for Recall@1 and mean reciprocal rank (MRR) as well as across all \textbf{215}
All-28 tests (43 contrasts $\times$ 5 metrics).

\begin{table}[t]
\centering
\footnotesize
\setlength{\tabcolsep}{2.2pt}
\begin{tabular}{@{}clrrr@{}}
\toprule
ID & Memory (Raw $Q$, 0 Q-LLM) & 4K & 12K & 24K \\
\midrule
\multicolumn{5}{@{}l}{\textbf{1. Text-Only}} \\
-- & \Raw{} (57 meetings) & 4.65 & 19.60 & 34.09 \\
-- & \Raw{} (55 meetings) & 4.65 & 19.60 & 34.85 \\
\texttt{1a} & \Plain{} (95.0 w) & 6.03 & 23.89 & \textbf{40.13} \\
-- & \Plain{} (guided) & 7.88 & \textbf{24.49} & 36.31 \\
\texttt{1b} & \Sym{} (96.3 w) & 7.71 & 21.04 & 34.04 \\
\midrule
\multicolumn{5}{@{}l}{\textbf{2. Tags-Only} \emph{(Raw $Q \to$ tags, Mode~A)}} \\
\texttt{2a} & \Plain{} (untyped tags) & 3.20 & 10.72 & 17.93 \\
\texttt{2b} & STAR ($S,T$ tags) & 7.73 & 15.91 & 24.07 \\
\midrule
\multicolumn{5}{@{}l}{\textbf{3. Text + Tags Combined} \emph{(Mode~A)}} \\
\texttt{3a} & \Plain{} + untyped tags & 5.17 & 18.94 & 30.24 \\
\texttt{3b} & \Sym{} + $S,T$ tags & \textbf{8.64} & 18.75 & 32.96 \\
\bottomrule
\end{tabular}
\caption{Experiment~1 criterion recall (CR, \% of evidence criteria
met per question) on 33 cross-meeting questions, 111 criteria. IDs match
Table~\ref{tab:modes} (-- denotes Exp.~1-specific baselines). Vector
search stays within series at 4K, 12K, and 24K token budgets
(three-replicate mean), using raw $Q$ directly (0 Q-LLM; Mode~A for tag
channels). Guided \Plain{} preserves status and conditions; w denotes
words. Bold marks maxima.}
\label{tab:exp1}
\end{table}

\section{Experiment 1: Retrospective Evidence}
\label{sec:exp1}
\subsection{Task, Baselines, and Dense-Only Results}
\label{sec:exp1-main}
Experiment~1 covers 33 model-drafted, cross-audited questions (30 drafted
by GPT-6 Astra and audited by Claude Opus~5.5, 3 reversed; author
spot-checked before evaluation), 111 evidence criteria, and 31 topic
clusters. Criterion recall (CR) averages the fraction of criteria met per question.
A criterion requires all cited utterances (anchors) in any one sufficient
alternative (AND within, OR across alternatives). At 55 meetings the
macro ceiling is 88.64\% (micro: 99/111 = 89.19\%): 5 criteria need
utterances outside episode spans and 7 need excluded meetings; 68/111
span meetings. Baselines include unsummarized episode text (\Raw{}),
unguided \Plain{}, status-guided \Plain{} (preserving negation,
proposal/decision status, and conditions), \Sym{}, and Mode~A tags
with the full query.

\paragraph{Benchmark audit.}
In a human audit of all 33 questions (111 criteria), 28/33 (84.8\%)
questions and 84/111 (75.7\%) criteria were rated valid, with 0 invalid
(23/33 \emph{all-valid}, where both the question and every criterion were
rated valid; remaining items were marked ambiguous due to unfamiliar
terminology or missing context). For utterance grounding
across all 195 alternatives, a custom automated check adapting RAGAS
Faithfulness \citep{es2024ragas} to our AND/OR rule (atomic claim
entailment over merged anchor turns, OR across alternatives) achieved
0.976 mean best-alternative faithfulness, with 101/111 (91.0\%) criteria
fully supported. Restricting 24K evaluation to the 101 supported
criteria preserves all conclusions (\Sym{} vs.\ \Plain{} $-7.24$
percentage points [pp], $p{=}0.036$); on the 23 all-valid questions, \Sym{} still trails both
\Plain{} variants ($-1.38$ to $-2.17$ pp, $p{\ge}0.50$) while guided
\Plain{} narrowly leads (36.76\% vs.\ 35.97\%) and STAR tags still beat
untyped tags ($+7.25$ pp, $p{=}0.0093$).

In dense search (Table~\ref{tab:exp1}), \Sym{} leads \Plain{} at 4K
($+1.68$ pp, $p=0.234$), trails guided \Plain{} at 12K ($-3.45$ pp,
CI $[-7.07,-0.08]$, exact $p=0.0732$), and trails unguided \Plain{} at
24K ($-6.09$ pp, $[-11.57,-0.69]$, wins/losses/ties [W/L/T] 8/16/9,
nominal $p=0.0400$; Holm across 3 budgets $=0.1200$). Mode~A tags
give STAR the highest 4K recall (8.64\%). At 12K and 24K, adding tags
reduces \Plain{} recall ($-4.95$ pp, $p=0.0190$; $-9.90$ pp,
$p=0.0040$) and slightly lowers STAR recall (12K $-2.29$ pp, $p=0.422$;
24K $-1.08$ pp, $p=0.749$). STAR tags alone beat untyped tags at 4K
($+4.53$ pp, $p=0.0234$) and 24K ($+6.14$ pp, $p=0.0181$;
12K $+5.19$ pp, $p=0.0544$, non-significant). Unguided \Plain{} led overall at 24K (40.13\%) and guided \Plain{} at 12K
(24.49\%). This 24K lead is specific to dense search: under BM25 (STAR 22.85\% vs.\
\Plain{} 22.27\%, $+0.57$~pp, $p{=}0.814$) or equal-weight RRF of dense and BM25 rankings
(33.67\% vs.\ 33.48\%, $+0.19$~pp, $p{=}0.938$), both scored below dense
\Plain{} and differed by $<1$~pp; at 12K, hybrid nominally favored STAR
($+3.32$~pp, $p{=}0.065$) yet trailed dense \Plain{} (23.05\% vs.\
23.89\%; full table in Appendix~\ref{app:sensitivity}).

\subsection{Factors Consistent with the 24K Dense Loss}
Three descriptive diagnostics address STAR's $-6.09$ pp 24K dense deficit:
\begin{enumerate}
\item \textbf{Schema-induced homogenization.} Pooled within-series
cross-meeting pairwise cosine similarity is higher for STAR (0.4944)
than \Plain{} (0.4568), narrowing the same-meeting minus cross-meeting
gap from 0.0390 to 0.0260 (a $1.50\times$ larger gap for \Plain{}).
Of 111 criteria, 53 require combining $\ge 3$ episodes, making mid-rank
separation critical. At a fixed top-22 cutoff across all three
replicates, 27 of STAR's 31-hit net deficit in retrieved gold-bearing
episodes relative to \Plain{} (632 vs.\ 663 hits) occur on episodes
where STAR already cited all required utterances at write time (577
vs.\ 604), indicating weaker ranking separation rather than missing
citations.
\item \textbf{Length-packing effect.} STAR ranks longer episodes higher,
packing fewer distinct episodes into 24K tokens. Matching STAR's packed
episode count to \Plain{} raises STAR from 34.04\% to 35.51\% (and
matching \Plain{} to STAR lowers \Plain{} to 38.37\%), accounting for
24--29\% of the 24K gap (changing total tokens).
\item \textbf{Secondary-topic loss.} Mean within-episode utterance
coverage (over episode--replicate pairs) is 89.68\% for STAR vs.\
98.29\% for \Plain{} (maximum recall from cited spans alone: 79.29\%
vs.\ 85.94\%). Even when an utterance is cited, fitting an episode into
fixed STAR slots can drop a secondary topic: for example, in a meeting
episode whose long utterance discusses both staffing human operators for
a Wizard-of-Oz study and the SmartKom multimodal dialogue project, \Plain{} retains both topics and ranks the episode
6th--10th across generations, whereas STAR focuses on the primary topic
and ranks it 236th--260th.
\end{enumerate}

\begin{table*}[t]
\centering
\small
\setlength{\tabcolsep}{1.5pt}
\begin{tabular}{@{}cllcrrrrrrc@{}}
\toprule
ID & Memory Representation & Query Matching & Q-LLM & R@1 & R@4 & R@8 & MRR & Bud & C20 & $r_{1/2/3}$ R@1 \\
\midrule
\multicolumn{11}{@{}l}{\textbf{1. Text-Only} \emph{(episode summaries only; no concept tags)}} \\
\texttt{1a} & \Plain{} (baseline, 95.0 w) & Raw $Q$ & 0 & 63.10 & 88.10 & 88.10 & .7380 & 90.48 & 60.0 & 67.9/46.4/75.0 \\
\texttt{1b} & \Sym{} ($S,T,A,R$, 96.3 w) & Raw $Q$ & 0 & \textbf{75.00} & \textbf{89.29} & \textbf{92.86} & \textbf{.8140} & \textbf{94.05} & \textbf{76.7} & 64.3/82.1/78.6 \\
\texttt{1c} & \Asym{} ($S,T$ only) & Split $S_q,T_q$ & 1 & 70.24 & 80.95 & 90.48 & .7652 & \textbf{94.05} & 73.3 & 67.9/75.0/67.9 \\
\midrule
\multicolumn{11}{@{}l}{\textbf{2. Tags-Only} \emph{(typed STAR $S,T$ tags vs.\ untyped tags from \Plain{})}} \\
\texttt{2a} & \Plain{} (untyped tags) & Raw $Q \to$ tags (Mode~A) & 0 & 35.71 & 65.48 & 73.81 & .4964 & 73.81 & 38.3 & 46.4/25.0/35.7 \\
\texttt{2b} & STAR ($S,T$ tags) & Raw $Q \to$ tags (Mode~A) & 0 & 64.29 & 79.76 & 84.52 & .7189 & 86.90 & 68.3 & 75.0/60.7/57.1 \\
\texttt{2c} & STAR ($S,T$ tags) & Split $S_q,T_q \to$ tags (Mode~A) & 1 & 64.29 & 83.33 & 88.10 & .7421 & 90.48 & 65.0 & 75.0/57.1/60.7 \\
\subrule{11}
\texttt{2d} & \Plain{} (untyped tags) & Whole-query T2T (Mode~B) & 1 & 67.86 & 85.71 & 92.86 & .7695 & 94.05 & 70.0 & 71.4/53.6/78.6 \\
\texttt{2e} & STAR ($S,T$ tags) & Split-query T2T (Mode~B) & 2* & \textbf{84.52} & \textbf{96.43} & \textbf{98.81} & \textbf{.8976} & \textbf{100.0} & \textbf{88.3} & 82.1/82.1/89.3 \\
\midrule
\multicolumn{11}{@{}l}{\textbf{3. Text + Tags Combined} \emph{(mean cosine fusion; ordered by Q-LLM budget so matched pairs sit adjacent)}} \\
\texttt{3a} & \Plain{} + untyped tags & Raw $Q$ (Mode~A) & 0 & 60.71 & 82.14 & 88.10 & .7146 & 90.48 & 56.7 & 71.4/57.1/53.6 \\
\texttt{3b} & \Sym{} + $S,T$ tags & Raw $Q$ (Mode~A) & 0 & 73.81 & 88.10 & 91.67 & .8055 & 91.67 & 75.0 & 71.4/75.0/75.0 \\
\subrule{11}
\texttt{3c} & \Asym{} + $S,T$ tags (no $A,R$) & Split $S_q,T_q$ (Mode~A) & 1 & 72.62 & 90.48 & 95.24 & .8054 & 95.24 & 78.3 & 75.0/75.0/67.9 \\
\texttt{3d} & \Sym{} + $S,T$ tags (with $A,R$) & Split $S_q,T_q$ (Mode~A) & 1 & 79.76 & 90.48 & 97.62 & .8549 & 98.81 & 81.7 & 82.1/82.1/75.0 \\
\subrule{11}
\texttt{3e} & \Plain{} + untyped tags & Whole-query T2T (Mode~B) & 1 & 80.95 & 92.86 & \textbf{98.81} & .8694 & 98.81 & 81.7 & 85.7/75.0/82.1 \\
\texttt{3f} & \Sym{} + $S{\cup}T$ tags & Whole-query T2T (Mode~B) & 1 & 86.90 & 96.43 & 97.62 & .9151 & \textbf{100.0} & \textbf{91.7} & 82.1/92.9/85.7 \\
\subrule{11}
\texttt{3g} & \Plain{} + untyped tags & Split-query T2T (Mode~B) & 2* & 82.14 & 92.86 & 96.43 & .8766 & 96.43 & 83.3 & 85.7/78.6/82.1 \\
\texttt{3h} & \Sym{} + $S,T$ tags (with $A,R$) & Split-query T2T (Mode~B) & 2* & 86.90 & \textbf{98.81} & \textbf{98.81} & \textbf{.9244} & 98.81 & 88.3 & 89.3/89.3/82.1 \\
\texttt{3i} & \Asym{} + $S,T$ tags (no $A,R$) & Split-query T2T (Mode~B) & 2* & \textbf{88.10} & 96.43 & \textbf{98.81} & .9231 & \textbf{100.0} & \textbf{91.7} & 85.7/89.3/89.3 \\
\bottomrule
\end{tabular}
\caption{Experiment~2 exploratory within-series dense search (All-28,
three-replicate mean; IDs and Q-LLM match Table~\ref{tab:modes}). Mode~A
matches query text to tags; Mode~B uses T2T (Eq.~\ref{eq:t2t}). Bud =
12K hit rate (\%), C20 = Clean-20 R@1 (\%), $r_{1/2/3}$ = per-rep R@1
(\%). Bold marks within-block maxima.}
\label{tab:exp2-main}
\end{table*}

\section{Experiment 2: Precedent Retrieval}
\label{sec:exp2}
\subsection{Benchmark, Metrics, and Leakage Audit}
Experiment~2 reuses the exact same Experiment~1 episodic memories
without regeneration. Separate GPT-6 Astra calls drafted and audited
queries from the 55 raw meeting transcripts and their fixed episode
spans (restricting gold anchors to covered utterances, with no access to
memories or rankings). Each query describes only a past situation and
task, omitting the resulting actions and outcomes. To prevent answer
leakage and trivial identifier matching, stem filters rejected queries
containing action/result terms, meeting identifiers, or speaker names
from every query; post-split validation required zero repairs.

\paragraph{Question-only probe and stratification.}
Because ICSI is public and some problems have standard solutions, we gave
each query \emph{alone} (no context) to GPT-6 Astra before retrieval and
checked if its \emph{probe answer} matched the gold action or result.
Across 80 candidates (79 probed; 26 missed across 22 clusters), grounding,
completeness, and leakage audits kept 28 queries across 26 clusters (5
Bed, 9 Bmr, 14 Bro; 127 alternatives): 11 queries missed by the probe (Unguessed~11,
11 clusters, mean 3.00 alternatives) and 17 answered correctly
(Guessed~17, mean 5.53). Excluding 8 queries whose probe
answers matched corpus terms (e.g., FrameNet, Aurora) defines
\textbf{Clean-20} as a stricter pretraining-exposure proxy.

\paragraph{Metrics.}
Recall@$k$ (R@$k$) scores 1 if the top $k$ episodes jointly cover all required
utterances of any gold alternative, else 0; Bud applies the same rule
within 12K tokens. MRR averages the reciprocal rank of the first
\emph{single} episode covering a complete alternative (no partial credit).

\paragraph{Query-tag leakage and human audit.}
Because Mode~B generates query tags without applying the answer-term
filter, we checked all 125 query tags for leakage of gold action or
result terms: 0 of 11 unguessed queries and only 2 of 17 guessed queries
showed any term overlap, defining \textbf{No-Leak-26} ($n{=}26$;
Section~\ref{sec:robustness}). In a two-stage human audit of all 28
questions and 127 alternatives (first rating answer predictability from
each query alone, then checking answer leakage and binary validity
against the cited source utterances), all 28 original questions passed
the human leakage check and all 127 alternatives were rated valid (16
with reviewer reservations across 8 queries), while 22/28 (78.6\%) were
rated hard to predict (\textbf{Human-Hard}; 10/11 in Unguessed~11, 0
easy).

\subsection{Main Results Across Retrieval Modes}
Table~\ref{tab:exp2-main} reports all 17 All-28 configurations
(\texttt{1a}--\texttt{3i}, matching Table~\ref{tab:modes}) across three
blocks.

\paragraph{1. Text-Only (Block~1).}
\Sym{} and \Plain{} achieve comparable Recall@4, while \Sym{} trends
higher on Recall@1 (75.00\% vs.\ 63.10\%, $+11.90$ pp, $p=0.0598$;
Clean-20 $+16.67$ pp, $p=0.0459$). Mean cosine lifts \Asym{} over RRF
($p=0.0078$), though omitting $A,R$ leaves text-only \Asym{} (70.24\%)
behind \Sym{}.

\paragraph{2. Tags-Only: STAR vs.\ Untyped (Block~2).}
Tags derived from STAR $S$ and $T$ fields strongly outperform untyped
tags from \Plain{} in both modes, including under identical split
queries (Table~\ref{tab:exp2-ablation}D: Mode~A $+38.10$~pp Recall@1,
global $p_{\mathrm{Holm}}{=}0.0181$; Mode~B $+14.29$~pp, nominal
$p{=}0.0200$). At 0 Q-LLM (Mode~A, raw $Q$), STAR $S,T$ tags beat
untyped tags by $+28.57$ pp Recall@1 (64.29\% vs.\ 35.71\%, $p=0.0042$)
and $+0.2225$ MRR ($p=0.0059$); splitting $(S_q,T_q)$ keeps the same
$+28.57$ pp lead over raw untyped tags (6-contrast Holm $p=0.0189$).
Under Mode~B T2T, STAR $S,T$ tags also beat unsplit untyped tags on
Recall@1 (84.52\% vs.\ 67.86\%, $+16.67$ pp, $p=0.0259$), Recall@4
($+10.71$ pp, $p=0.0312$), and MRR ($+0.1280$, 6-contrast Holm
$p=0.0223$).

\begin{table*}[t]
\centering
\small
\setlength{\tabcolsep}{6pt}
\begin{tabular}{@{}lrrrrrrr@{}}
\toprule
 & \multicolumn{2}{c}{\textbf{(1) Default}} & \multicolumn{2}{c}{\textbf{(2) Ablated}} & & \multicolumn{2}{c}{\textbf{Nominal $p$}} \\
\cmidrule(lr){2-3}\cmidrule(lr){4-5}\cmidrule(lr){7-8}
Setting (Table~\ref{tab:modes} ID) & R@1 (\%) & MRR & R@1 (\%) & MRR & $\Delta$R@1 & R@1 & MRR \\
\midrule
\multicolumn{8}{@{}l}{\textbf{A. Type-Routing Alignment:} \emph{(1) Type-matched ($S_q{\to}S, T_q{\to}T$) vs.\ (2) Swapped ($S_q{\to}T, T_q{\to}S$)}} \\
Text-only (\texttt{1c}) & 70.24 & .765 & 48.81 & .610 & $+21.43$ & .0034 & .0012 \\
Mode~A combined (\texttt{3c}) & 72.62 & .805 & 48.81 & .605 & $+23.81$ & .0079 & .0020 \\
Mode~B combined (\texttt{3i}) & 88.10 & .923 & 65.48 & .758 & $+22.62$ & .0017 & .0007 \\
\midrule
\multicolumn{8}{@{}l}{\textbf{B. Score Fusion Rule:} \emph{(1) Mean Cosine vs.\ (2) RRF ($c=60$) on \Asym{}}} \\
Text-only (\texttt{1c}) & 70.24 & .765 & 60.71 & .712 & $+9.52$ & .0078 & .0042 \\
Mode~A combined (\texttt{3c}) & 72.62 & .805 & 65.48 & .749 & $+7.14$ & .188 & .0411 \\
Mode~B combined (\texttt{3i}) & 88.10 & .923 & 77.38 & .856 & $+10.71$ & .0156 & .0039 \\
\midrule
\multicolumn{8}{@{}l}{\textbf{C. Tag Content:} \emph{(1) Tag Name + 1-Sentence Description vs.\ (2) Tag Name Only}} \\
Mode~A tag-only (\texttt{2c}) & 64.29 & .742 & 28.57 & .434 & $+35.71$ & $<$.0001 & $<$.0001 \\
Mode~B tag-only (\texttt{2e}) & 84.52 & .898 & 50.00 & .595 & $+34.52$ & .0001 & $<$.0001 \\
Mode~B combined (\texttt{3i}) & 88.10 & .923 & 78.57 & .843 & $+9.52$ & .176 & .0527 \\
\midrule
\multicolumn{8}{@{}l}{\textbf{D. Same split query:} (1) STAR field tags vs.\ (2) untyped \Plain{} tags} \\
Mode~A tag-only (\texttt{2c}; query text $S_q,T_q$) & 64.29 & .742 & 26.19 & .412 & $+38.10$ & $<$.0001 & $<$.0001 \\
Mode~B tag-only (\texttt{2e}; query tags $\tags{S_q},\tags{T_q}$) & 84.52 & .898 & 70.24 & .781 & $+14.29$ & .0200 & .0138 \\
\bottomrule
\end{tabular}
\caption{Pairwise controlled ablations on All-28 (three-replicate mean);
$\Delta$R@1 $=$ (1) $-$ (2) (pp). Nominal $p$: two-sided exact sign-flip
test. Query-level R@1 wins/losses: RRF 0/8 (\texttt{1c}), 0/7
(\texttt{3i}) in Axis~B; STAR 7/0 vs.\ untyped tags on Clean-20 in
Axis~D Mode~B ($p{=}0.0156$).}
\label{tab:exp2-ablation}
\end{table*}

\paragraph{3. Text + Tags Combined (Block~3).}
(1) \emph{Mode~A (0--1 Q-LLM):} Split-query Mode~A fusion yields
non-significant All-28 Recall@1 differences (72.62--79.76\%); fusion with the raw full query (73.81\%) slightly trails text-only \Sym{}.
(2) \emph{Mode~B vs.\ text-only \Plain{}:} Fused STAR+tag T2T reaches
86.90--88.10\% Recall@1 and 0.915--0.924 MRR, with a $+1.19$~pp R@1
difference between \texttt{3i} and \texttt{3h} (exact $p=1.00$). Over text-only \Plain{} (63.10\%, Block~1),
\Sym{} + $S,T$ tags (T2T) gains $+23.81$ pp Recall@1 ($p=0.0007$) and
$+0.1864$ MRR ($p=0.00012$), and \textbf{the MRR gain survives global
Holm correction across all 215 All-28 tests ($p_{\mathrm{Holm}}=0.0256$).}
Low \Plain{} Recall@1 in $r_2$ (46.4\%) amplifies the 3-rep Recall@1
margin.
(3) \emph{Stage-matched vs.\ tagged \Plain{}:} Because query tagging
also lifts \Plain{} (80.95\% at 1 Q-LLM; 82.14\% at 2* Q-LLM), STAR's
margins over adjacent tagged \Plain{} rows are smaller and positive
($+4.76$ to $+5.95$ pp All-28; $+5.00$ to $+10.00$ pp Clean-20) but
non-significant at $n=28$ ($p=0.395$--$0.547$; all 95\% CIs include~0).

\subsection{Mechanism and Fairness Ablations}
\label{sec:exp2-ablation}
To isolate which design choices drive the Mode~A and Mode~B gains,
Table~\ref{tab:exp2-ablation} runs four controlled ablations on all 28
evaluation queries:
\begin{enumerate}
\item \textbf{Field distinction and routing (Axis~A).}
Matched types ($S_q\!\to\!S, T_q\!\to\!T$) strongly beat \emph{Swapped}
($S_q\!\to\!T, T_q\!\to\!S$), which drops R@1 by 21--24~pp across modes
($p<0.008$; Table~\ref{tab:exp2-ablation}A), showing distinct,
non-interchangeable $S/T$ semantics. Against \emph{4-Way} averaging
(forcing half the weight onto cross-type pairs), matched routing gains
$+8.33$--$11.90$~pp R@1 (text-only: R@1 $p{=}0.0469$, MRR $p{=}0.0298$;
Mode~B MRR $p{=}0.0469$; Mode~A/B R@1 n.s.). Conversely, pooling generated STAR tags ($\tags{S_e}\cup\tags{T_e}$) lets
T2T select the closest document tag for each query tag, retaining 84.52\% tag-only R@1 ($p{=}1.00$
vs.\ \texttt{2e}) and 88.10--89.29\% when fused with STAR text (matching
or exceeding routed \texttt{3h}/\texttt{3i}; details in
Appendix~\ref{app:sensitivity}). Thus $S,T$ carry distinct cues (swapping
cuts R@1; pooling keeps Mode~B accuracy), leaving write-time separation
a hypothesis.
\item \textbf{Score fusion rule (Axis~B).}
Comparing raw cosine averaging (\emph{Mean Cosine}) against rank-only
reciprocal rank fusion (\emph{RRF}, $c{=}60$; \citealp{cormack2009rrf})
on \Asym{}, preserving cosine magnitudes wins on MRR in every mode
($p\le 0.0411$) and lifts Mode~B Recall@1 by $+10.71$ pp ($p{=}0.0156$;
Table~\ref{tab:exp2-ablation}B).
\item \textbf{Tag content: name plus description vs.\ name only (Axis~C).}
Stripping the one-sentence description to embed \texttt{name} alone
causes a steep drop in tag-only Recall@1 ($-35.7$ pp in Mode~A, $-34.5$
pp in Mode~B; $p\le 0.00014$), though episode text cushions most of the
loss (Table~\ref{tab:exp2-ablation}C).
\item \textbf{Write-time tag typing under identical split queries (Axis~D).}
To test whether \texttt{2c}/\texttt{2e} won merely because STAR splits
queries into $(S_q,T_q)$, we feed the \emph{exact same} $(S_q,T_q)$ inputs
and query tags into \Plain{}'s untyped tags $\tags{P_e}$. Even with
identical split queries, STAR $S,T$ tags stay far ahead in Mode~A
($+38.10$ pp R@1, global $p_{\mathrm{Holm}}{=}0.0181$) and Mode~B
($+14.29$ pp, $p{=}0.0200$; Table~\ref{tab:exp2-ablation}D, and
$+13.10$--$14.29$~pp when STAR tags are pooled, $p{\le}0.0168$). Thus
query splitting alone does not explain the gap; because source text and
tagging prompts also differ from \Plain{}, isolating $A,R$ exclusion from
per-field $S$/$T$ extraction under matched text and tag counts remains a
future $S\oplus T$ control.
\end{enumerate}

\subsection{Robustness, Replicate Spread, and Worked Cases}
\label{sec:robustness}
\paragraph{Unguessed strata and leakage sensitivity.}
Table~\ref{tab:exp2-robust} summarizes the two strictest robustness
subsets and 3-rep spread. On Unguessed~11 (11 queries $\times$ 3 reps
$=33$ trials), fused STAR+tag systems retain a large lead over text-only
\Plain{} ($+30.30$~pp R@1 for \Sym{}+$\tags{Q}$, $p{=}0.0312$), while
stage-matched margins over tagged \Plain{} are exploratory ($+12.12$~pp
for \texttt{3f} vs.\ \texttt{3e}, 29/33 vs.\ 25/33, $p{=}0.438$;
$+6.06$~pp for \texttt{3h}/\texttt{3i} vs.\ \texttt{3g}, 28/33 vs.\
26/33, each $p{=}0.750$). On No-Leak-26 ($n{=}26$), Mode~B fused
STAR+tag (\texttt{3f}/\texttt{3h}/\texttt{3i}) still beats text-only
\Plain{} (R@1 $p{\le}0.0031$, MRR $p{\le}0.0017$)
and Mode~B tag-only MRR stays significant ($p{=}0.0314$), while smaller
R@1 contrasts cross just above $p{=}0.05$. On \textbf{Human-Hard}
($n{=}22$), \Asym{}+$S,T$ tags (T2T) leads text-only \Plain{} by
$+22.73$~pp R@1 ($p{=}0.0078$); omitting all 16 alternatives with
reviewer reservations ($n{=}27$, 111 alternatives) yields $+23.46$~pp
($p{=}0.0022$).

\begin{table}[t]
\centering
\small
\setlength{\tabcolsep}{1.5pt}
\begin{tabular}{@{}clccr@{}}
\toprule
ID & Method & Ung.~11 & NL-26 & SD \\
 & & (R@1/MRR) & (R@1/MRR) & (pp) \\
\midrule
\multicolumn{5}{@{}l}{\textbf{Text-Only}} \\
\texttt{1a} & \Plain{} & 57.6/.671 & 62.8/.731 & 14.87 \\
\texttt{1b} & \Sym{} & 66.7/.739 & 75.6/.819 & 9.45 \\
\midrule
\multicolumn{5}{@{}l}{\textbf{Mode B: Directional Tag-to-Tag}} \\
\texttt{2d} & Untyped tags & 57.6/.702 & 69.2/.776 & 12.88 \\
\texttt{2e} & STAR $S,T$ tags & 72.7/.828 & 83.3/.890 & 4.12 \\
\texttt{3e} & \Plain{}+T2T & 75.8/.837 & 82.1/.872 & 5.46 \\
\texttt{3f} & \Sym{}+$\tags{Q}$ & \textbf{87.9}/\textbf{.919} & 87.2/.915 & 5.46 \\
\texttt{3g} & \Plain{}+split T2T & 78.8/.848 & 83.3/.880 & 3.57 \\
\texttt{3h} & \Sym{}+$S,T$ & 84.8/.917 & 87.2/\textbf{.925} & 4.12 \\
\texttt{3i} & \Asym{}+$S,T$ & 84.8/.909 & \textbf{88.5}/.924 & \textbf{2.06} \\
\bottomrule
\end{tabular}
\caption{Exp.~2 strata (three-replicate means; IDs in Table~\ref{tab:modes}).
Ung.~11 (Unguessed~11) comprises queries whose gold action/result the
question-only probe missed; NL-26 (No-Leak-26) excludes the two queries
with tag-stem overlap. SD is All-28 R@1 sample SD across replicates.
Bold marks best.}
\label{tab:exp2-robust}
\end{table}

\begin{table}[t]
\centering
\small
\setlength{\tabcolsep}{2pt}
\begin{tabular}{@{}p{0.97\columnwidth}@{}}
\toprule
\textbf{Case 1 (Exp.~2, Unguessed~11):}
\emph{Q} (abridged): Why does ASR degrade in overlapping close-talking
speech, and how are extra errors attributed? \emph{Query tags}: $S$
``Overlapping speech recognition degradation''; $T$ ``Interference error
attribution.'' \emph{STAR tags}: $S$ ``Background speech insertion
errors'' (\emph{``...background speech insertions accounted for most
additional recognition error during overlap''}); $T$ ``Region-restricted
error evaluation.'' \emph{Ranks}: \Plain{} (\texttt{1a}) 1/2/4; +T2T
(\texttt{3e}) 1/2/2; \Sym{} (\texttt{1b}) 8/1/3; \textbf{+whole-Q
(\texttt{3f}) 1/1/1; \Asym{}+T2T (\texttt{3i}) 1/1/1}.\\
\midrule
\textbf{Case 2 (Exp.~2, Unguessed~11):}
\emph{Q} (abridged): Cabling mistake drops one speaker's track; recover
usable audio. \emph{Untyped tag (absorbs $A$)}: ``Residual signal
reconstruction'' (\emph{``...subtracting known components from a mixed
signal''}). \emph{STAR tags}: $S$ ``Signal routing selection error'';
$T$ ``Channel recovery from recordings.'' \emph{Ranks}: \Plain{}
(\texttt{1a}) 4/4/1; +T2T (\texttt{3e}) 5/4/1; \Asym{} (\texttt{1c})
13/9/6; \Sym{}+split-Q (\texttt{3h}) 1/1/2; +whole-Q (\texttt{3f})
3/1/1; \Asym{}+T2T (\texttt{3i}) 2/1/3.\\
\midrule
\textbf{Case 3 (Exp.~1, Multi-topic failure):}
Long utterance mixes staffing the Wizard-of-Oz operator role with
SmartKom dialogue. \Plain{} ranks it 6/7/10 vs.\ \Sym{} 236/260/259.\\
\bottomrule
\end{tabular}
\caption{Worked examples ($r_1/r_2/r_3$ ranks; Cases~1--2: best gold
ranks, IDs match Table~\ref{tab:exp2-main}; Case~3: rank of the
illustrated gold-bearing episode).}
\label{tab:cases}
\end{table}

\paragraph{Observed spread across three replicates.}
Across $r_1$--$r_3$ with fixed query tags (Table~\ref{tab:exp2-robust}),
text-only \Plain{} (\texttt{1a}, 46.4--75.0\%, SD~14.87; rank-1-to-2
slips in $r_2$) and untyped T2T (\texttt{2d}, SD~12.88) fluctuated most.
Mode~B T2T narrowed observed 3-rep spread for both representations
(\texttt{3e} 5.46, \texttt{3g} 3.57; \texttt{3f} 5.46, \texttt{3h} 4.12,
\texttt{3i} 2.06, aided by near-ceiling scores); with $n{=}3$ replicates,
this records observed spread rather than a general stability guarantee.
Table~\ref{tab:cases} shows two unguessed precedent cases and the Exp.~1
multi-topic failure.

\paragraph{Answer concentration and discrete-graph sparsity.}
Across 393 (alternative, episode, replicate) triples (4 of 127
alternatives match two episodes), $A,R$ citations covered every required
utterance in 301 triples (76.59\%) vs.\ 185 (47.07\%) for $S,T$, citing
59.84\% vs.\ 49.15\% of episode utterances on average. In an $r_1$ pilot
discrete tag graph (cosine $\ge 0.75$), only 11 $S$-tag and 10 $T$-tag
within-series pairs reached cosine $\ge 0.75$ (7 cross-meeting each),
and 1-hop expansion slightly lowered R@8 and MRR, favoring continuous
T2T at this scale.

\section{Discussion and Enterprise Use Case}
\label{sec:discussion}
\paragraph{Conditional design rules.}
Write-time structuring is regime-dependent rather than universally
beneficial:
\begin{enumerate}
\item \textbf{Why fixed slots can hurt broad gathering (Exp.~1).}
STAR compresses episodes into canonical slots. For broad multi-topic
coverage, three observations align with STAR's lower dense recall: higher
cross-meeting similarity, fewer packed episodes, and dropped secondary
details. Unguided \Plain{} led at 24K and guided at 12K, unlike
BM25/hybrid (Section~\ref{sec:exp1-main}), while tags diluted \Plain{}.
\item \textbf{Why write-time STAR $S,T$ tagging helps precedents (Exp.~2).}
The same role-focused compression may help on $(S,T)$-only queries by
filtering out answer-side vocabulary (a hypothesis consistent with $A,R$
concentration and cabling-error Case~2 in Table~\ref{tab:cases}, though
Case~1 shows $S$ tags can retain result-like wording; an $S{\oplus}T$
control remains future work). Pooling kept Mode~B accuracy as T2T picks
the closest tag (Section~\ref{sec:exp2-ablation}). STAR tags+T2T+text
lead main-table R@1 (86.9--88.1\%; matched $+4.76$--$5.95$~pp n.s.;
$+12.12$/$+6.06$~pp on Unguessed~11).
\end{enumerate}

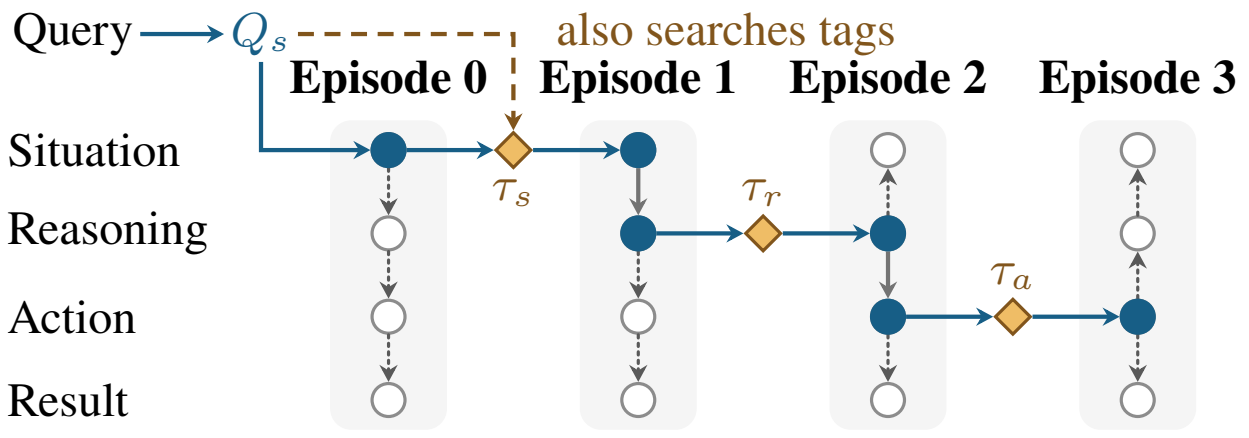
\begin{figure}[t]
\centering
\definecolor{trajectoryblue}{HTML}{175E86}
\definecolor{tagamber}{HTML}{EFBD66}
\definecolor{tagborder}{HTML}{81551C}
\begin{tikzpicture}[
  x=1pt,y=0.56pt,font=\footnotesize,line width=0.6pt,
  field/.style={circle,draw=black!45,fill=white,minimum size=6.2pt,inner sep=0pt},
  visited/.style={field,draw=trajectoryblue,fill=trajectoryblue},
  tag/.style={diamond,draw=tagborder,fill=tagamber,minimum size=6.8pt,inner sep=0pt},
  directed/.style={-{Stealth[length=3.2pt,width=3.4pt]}},
  route/.style={directed,draw=trajectoryblue,line width=.8pt},
  tagentry/.style={directed,draw=tagborder,line width=.8pt,densely dashed},
  within/.style={directed,draw=black!65,line width=.6pt,densely dotted,line cap=round}
]
  \foreach \i/\x in {0/72,1/119,2/166,3/213}{
    \fill[black!4,rounded corners=4pt] (\x-11,1) rectangle (\x+11,105);
    \node[font=\footnotesize\bfseries] at (\x,118) {Episode \i};
    \foreach \ftype/\y in {sit/95,why/67,act/39,out/11}
      \node[field] (\ftype\i) at (\x,\y) {};
  }
  \foreach \name/\y in {Situation/95,Reasoning/67,Action/39,Result/11}
    \node[anchor=west,inner sep=0pt] at (0,\y) {\name};
  \node[anchor=west,inner sep=1pt,font=\footnotesize] (query) at (0,134) {Query};
  \node[inner sep=1pt,text=trajectoryblue] (qSit) at (48,134) {$Q_s$};
  \draw[route] (query) -- (qSit);
  \draw[route] (qSit) |- (sit0);
  \foreach \fromfield/\tofield/\tagtype in {sit0/sit1/s,why1/why2/r,act2/act3/a}{
    \path (\fromfield) -- node[midway,tag] (tag_\tagtype) {} (\tofield);
    \draw[route] (\fromfield) -- (tag_\tagtype);
    \draw[route] (tag_\tagtype) -- (\tofield);
  }
  \node[below=1.6pt,inner sep=0pt,text=tagborder] at (tag_s.south) {$\tau_s$};
  \node[above=1.2pt,inner sep=0pt,text=tagborder] at (tag_r.north) {$\tau_r$};
  \node[above=1.2pt,inner sep=0pt,text=tagborder] at (tag_a.north) {$\tau_a$};
  \draw[tagentry] (qSit) -| (tag_s.north);
  \node[anchor=west,font=\small,text=tagborder] at (100,134) {also searches tags};
  \draw[route,draw=black!55] (sit1) -- (why1);
  \draw[route,draw=black!55] (why2) -- (act2);
  \draw[within] (sit0) -- (why0);
  \foreach \i in {0,1} \draw[within] (why\i) -- (act\i);
  \foreach \i in {2,3} \draw[within] (why\i) -- (sit\i);
  \draw[within] (act3) -- (why3);
  \foreach \i in {0,1,2,3} \draw[within] (act\i) -- (out\i);
  \foreach \fieldname in {sit0,sit1,why1,why2,act2,act3}
    \node[visited] at (\fieldname.center) {};
\end{tikzpicture}
\caption{SRAR-Tag traversal. The situation query $Q_s$ searches situation
nodes (solid) and tags (dashed). Diamonds link visited nodes (filled) by
situation, reasoning, or action tags ($\tau_s,\tau_r,\tau_a$).
Dotted links retrieve other types (open).}
\label{fig:enterprise-graph}
\end{figure}

\paragraph{Enterprise SRAR-Tag use case.}
An enterprise prototype adapts this pattern into a
Situation--Reasoning--Action--Result (\textbf{SRAR-Tag}) graph
(Figure~\ref{fig:enterprise-graph}), replacing Task with Reasoning and
traversing $\tau_s,\tau_r,\tau_a$ (following $\tau_a$ only from Action
nodes). Queries enter field nodes and typed tags before multi-hop
traversal over thousands of recurring episodes (vs.\ 55 sparse ICSI
meetings). In a 21-question expert A/B check, experts preferred SRAR-Tag
RAG over existing RAG 11 vs.\ 6 with 4 ties ($p{=}0.332$, exact sign
test), citing broader precedents and richer reasoning. Because ICSI did
not test Reasoning, Action tags, multi-hop traversal, or generation, this
is a use case, not a controlled benchmark.

\section{Limitations and Conclusion}
\subsection{Limitations}

\paragraph{Sample size, multiplicity, and controls.}
Exp.~2 tests 44 variants on 28 queries (26 clusters, 11 unguessed; 215
tests; Exp.~1: 33 queries, 31 clusters). Mode~B margins over tagged
\Plain{} are n.s.\ ($p{=}0.395$--$0.547$), while margins over text-only
\Plain{} are amplified by its low $r_2$ R@1 (46.4\%); 7/215 survive
global Holm (Appendix~\ref{app:limitations}). Larger benchmarks and an
$S{\oplus}T$ control remain future work.

\paragraph{Gold labels and audit scope.}
Gold labels are LLM-generated (GPT-6 Astra drafted/audited Exp.~2 and
generated memories/tags). One non-expert reviewer audited both sets
(precluding inter-annotator agreement; 16 Exp.~2 alternatives flagged;
narrower Exp.~1 24K gap on the 23 all-valid questions), and Exp.~1
grounding used same-family RAGAS (Appendix~\ref{app:limitations}).

\paragraph{Incomplete relevance judgments.}
Without broad human relevance pooling, a blind cross-family LLM audit of
all 39 unique Exp.~2 Mode~B Top-1 misses found 1/39 (consensus) to 3/39
(union) valid precedents: STAR kept higher observed R@1 than
stage-matched \Plain{}, while the top STAR variant shifted among
\texttt{3f}/\texttt{3h}/\texttt{3i} (Appendix~\ref{app:limitations}).

\paragraph{Model and segmentation scope.}
Runs share one embedder (\texttt{text-embedding-3-large}), one generator,
and coarse ICSI spans; Clean-20 and Unguessed~11 overlap.

\subsection{Conclusion}
Evaluating a \emph{Schema-Fixed, Content-Open} neuro-symbolic memory on
meeting archives reveals a task-, budget-, and retriever-conditional
trade-off. For broad gathering, unguided unstructured summaries led dense
recall at our largest tested budget, unlike BM25/hybrid. For $S,T$-only
precedents, combining episode text with STAR $S,T$ concept tags achieved
the highest Recall@1 in our main comparison; STAR $S,T$ tags beat
untyped tags and swapping $S,T$ cut Recall@1, consistent with distinct
field cues. Symbolic type boundaries may thus suit write-time targeting
while open dense vectors capture content; enterprise SRAR-Tag corpora,
$S{\oplus}T$ controls, multiple model families, and multi-annotator
benchmarks remain future work.

\bibliography{references}

\ifincludeappendix
\appendix
\setcounter{table}{0}
\renewcommand{\thetable}{A\arabic{table}}
\setcounter{figure}{0}
\renewcommand{\thefigure}{A\arabic{figure}}

\section{Evaluation Workflow and Prompt Summary}
\label{app:prompts}

\begin{figure*}[t]
\centering
\definecolor{trajectoryblue}{HTML}{175E86}
\definecolor{tagamber}{HTML}{EFBD66}
\definecolor{tagborder}{HTML}{81551C}
\begin{tikzpicture}[
  x=1pt,y=1pt,font=\small,line width=0.6pt,
  box/.style={rounded corners=2.5pt,draw=black!55,fill=white,minimum height=22pt,inner xsep=3pt,inner ysep=2pt,align=center},
  membox/.style={box,draw=trajectoryblue!85,fill=trajectoryblue!8},
  tagbox/.style={box,draw=tagborder!85,fill=tagamber!22},
  evbox/.style={box,draw=black!65,fill=black!4},
  arr/.style={-{Stealth[length=3.3pt,width=3.5pt]},draw=black!65,line width=.75pt},
  barr/.style={-{Stealth[length=3.3pt,width=3.5pt]},draw=trajectoryblue,line width=.75pt}
]
  \node[evbox,minimum width=62pt,minimum height=76pt] (src) at (31,58)
    {\textbf{ICSI Corpus}\\57 mtgs\\(55 kept,\\1,145 ep.\\GPT-6.1 Sol)};

  \node[anchor=west,font=\small\bfseries,text=trajectoryblue] at (70,126) {Write-Time Memory \& Tag Indexing (3 replicates $r_1$--$r_3$, zero Q/gold access)};
  \node[membox,minimum width=96pt] (wsum) at (120,98) {\textbf{Memory Writers}\\GPT-6 Astra:\\\Plain{} vs.\ STAR};
  \node[tagbox,minimum width=102pt] (wtag) at (232,98) {\textbf{Grounded Tagging}\\$S,T$ vs.\ untyped\\(substring gate)};
  \node[membox,minimum width=98pt] (wemb) at (346,98) {\textbf{Dense Index}\\Ep.\ \& tag vecs\\(3,072-d, L2)};
  \draw[barr] (src.north) |- (wsum.west);
  \draw[barr] (wsum.east) -- (wtag.west);
  \draw[barr] (wtag.east) -- (wemb.west);

  \draw[dashed,draw=black!45,line width=.7pt] (68,70) -- (400,70);
  \node[fill=white,inner sep=2pt,font=\small\itshape,text=black!65] at (234,70)
    {Writers: no Q/gold access; benchmarks: no retrieval outputs};

  \node[anchor=west,font=\small\bfseries,text=black!80] at (70,55) {Exp.~1 Benchmark (Retrospective Evidence: 33 Qs, 111 criteria)};
  \node[evbox,minimum width=96pt] (e1a) at (120,28) {\textbf{Catalog \& Draft}\\Series catalogs $\to$\\cross-mtg Qs};
  \node[evbox,minimum width=102pt] (e1b) at (232,28) {\textbf{Dual Survey}\\Astra / Opus~5.5\\AND/OR anchors};
  \node[evbox,minimum width=98pt] (e1c) at (346,28) {\textbf{Audit \& Ground}\\Human (33 Qs)\\+ RAGAS check};
  \draw[arr] (src.east |- 0,28) -- (e1a.west);
  \draw[arr] (e1a.east) -- (e1b.west);
  \draw[arr] (e1b.east) -- (e1c.west);

  \node[anchor=west,font=\small\bfseries,text=black!80] at (70,0) {Exp.~2 Benchmark (Precedent Retrieval: 28 Qs, 127 alternatives)};
  \node[evbox,minimum width=96pt] (e2a) at (120,-27) {\textbf{Create ($S,T$)}\\Present-tense Q\\$\ge 3$ banned stems};
  \node[evbox,minimum width=102pt] (e2b) at (232,-27) {\textbf{Shard \& Probe}\\Raw scan +\\Q-only probe};
  \node[evbox,minimum width=98pt] (e2c) at (346,-27) {\textbf{Gate \& Audit}\\Stem filter +\\2-stage human};
  \draw[arr] (src.south) |- (e2a.west);
  \draw[arr] (e2a.east) -- (e2b.west);
  \draw[arr] (e2b.east) -- (e2c.west);

  \node[membox,fill=trajectoryblue!14,minimum width=76pt,minimum height=144pt] (eval) at (454,36)
    {\textbf{Offline}\\\textbf{Dense-Only}\\\textbf{Eval}\\4K/12K/24K\\R@$k$/MRR\\Sign-flip $p$\\\& Holm};
  \draw[barr] (wemb.east) -- (eval.west |- 0,98);
  \draw[arr] (e1c.east) -- (eval.west |- 0,28);
  \draw[arr] (e2c.east) -- (eval.west |- 0,-27);
\end{tikzpicture}
\caption{End-to-end memory indexing and benchmark evaluation workflow.
Memory and tag generation (top) and benchmark construction (middle,
bottom) precede dense-only scoring. The index uses
\texttt{text-embedding-3-large}. After scoring, the blind pooling audit judges non-gold top-ranked
episodes (Appendix~\ref{app:limitations}).}
\label{fig:app-workflow}
\end{figure*}
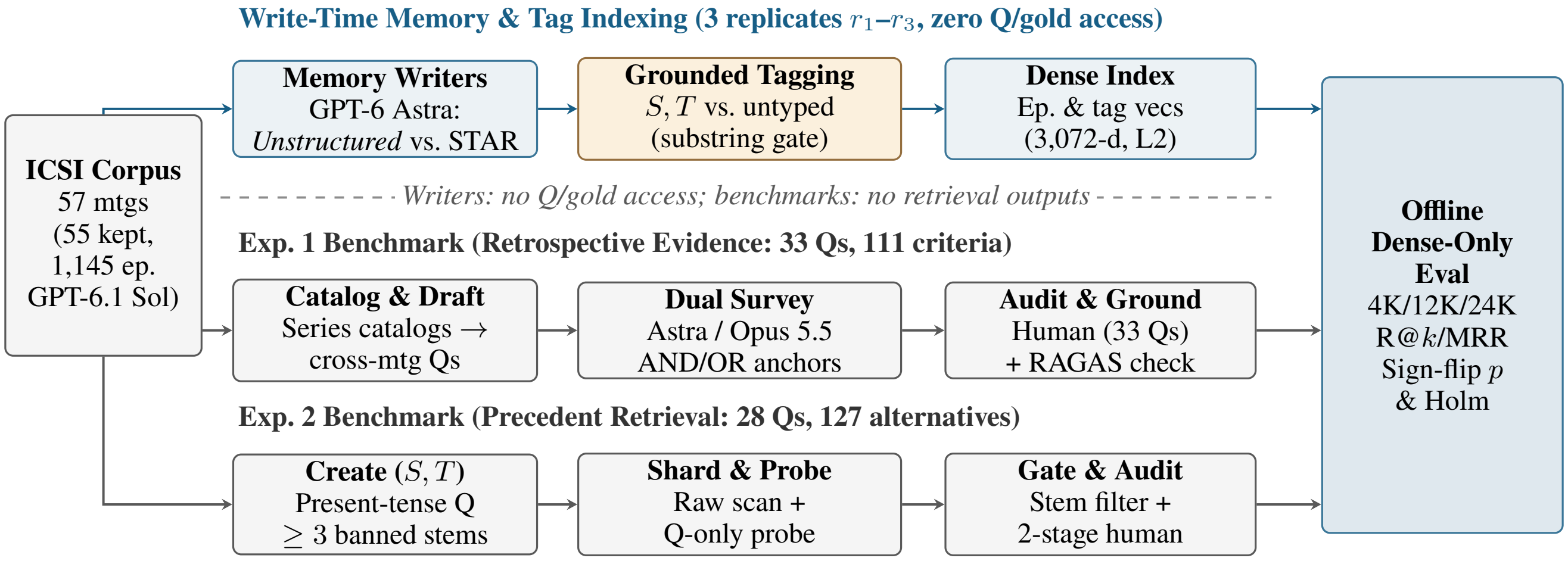

\begin{table*}[t]
\centering
\small
\setlength{\tabcolsep}{3pt}
\begin{tabular}{@{}p{0.17\textwidth}p{0.16\textwidth}p{0.39\textwidth}p{0.22\textwidth}@{}}
\toprule
Stage & Input & Core Instructions and Constraints & Output Schema \\
\midrule
{\raggedright \Plain{} writer} & {\raggedright Full transcript +\\episode spans} & {\raggedright Ordinary 80--120w single paragraph proportional to prominence; no status/negation guidance; facts grounded inside spans; zero Q/gold access.} & {\raggedright\texttt{\{episode\_id, text,}\\\texttt{evidence\_spans\}}} \\
\addlinespace[2.5pt]
{\raggedright STAR writer} & {\raggedright Full transcript +\\episode spans} & {\raggedright Grounded $S,T,A,R$ prose (80--120w across $S,T,A$; $R$ separate); leave unsupported fields empty ($R{=}\emptyset$ if unobserved); preserve negation, status, uncertainty; field spans.} & {\raggedright\texttt{\{episode\_id, S, T,}\\\texttt{A, R\}} (text, spans)} \\
\addlinespace[2.5pt]
{\raggedright Concept-tag extraction} & {\raggedright Single $S_e,T_e,P_e$\\or $Q,S_q,T_q$} & {\raggedright Extract 1--2 tags per $S/T$ (1--4 per $P_e$ or $Q$): reusable 2--6w \texttt{name}, 1-sentence \texttt{description}, verbatim \texttt{support\_quote} substring; no person/project IDs or invented $A/R$.} & {\raggedright\texttt{\{item\_id, tags:[name,}\\\texttt{description, support\_quote]\}}} \\
\addlinespace[2.5pt]
{\raggedright Query decomposition} & {\raggedright Raw query $Q$\\alone} & {\raggedright Split stated $Q$ into self-contained $S_q,T_q$ (1--2 sentences each); use stated facts only; strictly forbid proposing or guessing $A/R$ (no HyDE).} & {\raggedright\texttt{\{S\_query, T\_query\}}} \\
\addlinespace[2.5pt]
{\raggedright Exp.~1 dataset construction} & {\raggedright Series transcripts\\(no episodes)} & {\raggedright 6-stage pipeline: Catalog (schema-free) $\to$ Draft (cross-meeting Q + minimal criteria) $\to$ dual-model Survey $\to$ transcript Reconcile $\to$ Quality (AND/OR supports) $\to$ Topics dedup.} & {\raggedright\texttt{\{Q, criteria,}\\\texttt{AND/OR anchors\}}} \\
\addlinespace[2.5pt]
{\raggedright Exp.~2 query creation \& audits} & {\raggedright Raw transcripts\\+ episode spans} & {\raggedright Present-tense $S,T$-only Q + $\ge 3$ forbidden $A/R$ stems; exhaustive raw shard Audit collecting all valid OR alternatives with exact quotes; Final Audit for grounding, no-leak, completeness, and clustering.} & {\raggedright\texttt{\{Q, forbidden\_terms,}\\\texttt{alternatives:[}\\\texttt{anchors, quotes,}\\\texttt{specific\_ar]\}}} \\
\addlinespace[2.5pt]
{\raggedright Exp.~2 question-only probe} & {\raggedright Raw query $Q$\\(no context)} & {\raggedright Single best concrete guess of historical mechanism, tool, or outcome (no generic advice); Final Audit sets \texttt{guessed\_specific\_ar} to split Unguessed~11 vs.\ Guessed~17.} & {\raggedright\texttt{\{specific\_ar\_guess\}}} \\
\bottomrule
\end{tabular}
\caption{Compact summary of all generation, tagging, query-splitting,
and benchmark-construction prompts (full verbatim text and SHA-256
manifests will accompany the artifact release).}
\label{tab:app-prompts}
\end{table*}

Figure~\ref{fig:app-workflow} summarizes our workflow separating
write-time memory and tag indexing from Exp.~1 and Exp.~2
benchmark construction, and Table~\ref{tab:app-prompts} summarizes all
seven prompt families. Document tagging used 572 batches across the three replicates (1,067,541
input, 1,121,679 output, and 11,915 reasoning tokens; 0 repairs). Query
processing for the 28 Exp.~2 precedent queries used 6 tagging batches
(2 whole-query: 2,744 input / 2,984 output / 24 reasoning tokens; 2
situation + 2 task: 4,567 input / 4,491 output / 130 reasoning tokens;
0 repairs) plus 28 decomposition calls (12,874 input / 1,979 output / 0
reasoning tokens; 17,441 input and 6,470 output tokens end-to-end for
decompose-then-tag). Offline replay verifies all 1,608 archived files and
three ablation bundles via SHA-256 checksums across 37,873 tag vectors
(35,754 unique strings; plus frozen episode and summary vectors) and
passes 79 unit/contract tests.

\section{Detailed Limitations Analyses}
\label{app:limitations}

\paragraph{Multiplicity, Holm survivors, and control scope.}
Across all 215 All-28 Exp.~2 tests (designated 43 contrasts $\times$ 5
metrics), only 7 survive global step-down Holm-Bonferroni adjustment: 4
bare-name ablations (Axis~C), 2 Mode~A split-query tag controls
(Axis~D), and \Sym{} + $S,T$ tags (T2T) vs.\ text-only \Plain{} on MRR
($p_{\mathrm{Holm}}{=}0.0256$). In the post-hoc 6-contrast family
(\texttt{1a}/\texttt{1b}/\texttt{1c} vs.\ \texttt{3i}, \texttt{1a} vs.\
\texttt{3f}, \texttt{2a} vs.\ \texttt{2c}, \texttt{2d} vs.\ \texttt{2e}),
all six MRR contrasts survive ($p_{\mathrm{Holm}}\le 0.0312$); in the
8-contrast family (adding \texttt{3e} vs.\ \texttt{3f} and \texttt{3g}
vs.\ \texttt{3i}), five of six survive ($p_{\mathrm{Holm}}\le 0.0446$,
with \Sym{} \texttt{1b} vs.\ \texttt{3i} at $0.094$), while stage-matched
Mode~B margins over tagged \Plain{} remain non-significant ($p{=}0.395$--$0.547$;
8-contrast Holm-adjusted $0.789$ for \texttt{3f} vs.\ \texttt{3e} and
\texttt{3i} vs.\ \texttt{3g}). Low $r_2$ \Plain{} R@1 (46.4\%) amplifies 3-rep
margins over text-only \Plain{}. Separating write-time $A,R$ exclusion
from $S$/$T$ splitting via a matched concatenated $S\oplus T$
untyped-tag control remains future work.

\paragraph{Gold-label construction and human audit scope.}
Because GPT-6 Astra both drafted/audited Exp.~2 and generated all
memories and tags, same-family affinity cannot be excluded. Human audits
of Exp.~1 (33 queries, 111 criteria) and Exp.~2 (28 queries, 127
alternatives) were performed blindly by a single non-expert reviewer
without inter-annotator agreement: Exp.~2 used a binary rubric with 16
alternatives across 8 queries carrying reviewer reservations, and
Exp.~1's 24K STAR deficit narrows on the 23 all-valid queries ($-1.38$
to $-2.17$ pp, $p\ge 0.50$). Exp.~1 utterance grounding used custom
same-family RAGAS Faithfulness adapted to our AND/OR rule across all 195
alternatives without human grounding calibration.

\paragraph{Post-hoc blind Top-1 pooling audit (Exp.~2).}
To test whether incomplete relevance judgments distort Exp.~2 rankings,
we collected every non-gold Top-1 episode returned by the five Mode~B
combined systems in Table~\ref{tab:exp2-main} (\texttt{3e}--\texttt{3i},
28 queries $\times$ 3 replicates $\times$ 5 systems $=420$ trials),
yielding 63 miss trials and 39 unique $(\text{query}, \text{episode})$
pairs across 11 queries (0 partial gold overlaps; 10/39 in the same
meeting as a gold alternative). Two independent cross-family LLM judges,
GPT-6.2 Astra (same model family as the gold creator) and Claude
Opus~5.5, audited all 39 pairs without system IDs, ranks, candidate
generated summaries, or prior verdicts, while receiving the query,
existing gold alternative summaries, candidate episode ID, same-meeting
flag, and raw candidate utterances under a 3-tier rubric:
\textbf{T1} (clear unlabeled valid precedent satisfying both $S$ and $T$
constraints with concrete historical $A/R$), \textbf{T2} (partial,
adjacent, or domain-related miss lacking a key constraint), and
\textbf{T3} (clearly irrelevant wrong hit).

The two judges achieved \textbf{82.1\%} exact 3-tier agreement
(32/39) and \textbf{94.9\%} binary agreement on T1 versus the other
tiers (37/39, Cohen's $\kappa{=}0.480$). Tier counts were T1/T2/T3 $=$ 1/26/12 for Claude
Opus~5.5 and 3/29/7 for GPT-6.2 Astra. Both judges flagged the same
pair, a Bmr episode immediately preceding its gold episode in the same
meeting (3/63 miss trials across \texttt{3e}, \texttt{3f}, and
\texttt{3g}); GPT-6.2 Astra additionally flagged one Bmr and one Bro
pair. As Table~\ref{tab:app-pooling} shows, rescuing T1 hits leaves the
1-Q-LLM margin (\texttt{3f} vs.\ \texttt{3e}) unchanged at $+5.95$~pp
and preserves STAR's higher observed R@1 over stage-matched \Plain{} at
2* Q-LLM ($+3.57$ to $+5.95$~pp). However, top-rank ordering among STAR
variants shifts across gold definitions: \texttt{3i} leads alone under
original gold (74/84, 88.10\%), \texttt{3f} and \texttt{3i} tie for
first under the consensus T1=1 expansion (74/84 each, 88.10\%), and
\texttt{3h} leads under the union T1=3 expansion (76/84, 90.48\%, ahead
of \texttt{3f} and \texttt{3i} at 75/84, 89.29\%, where all $+3$ trials
for \texttt{3h} come from the single Bro pair flagged only by GPT-6.2
Astra). Most non-gold Top-1
hits (26--29/39) are T2 near-misses that share the domain yet violate a
query constraint. All 39 blinded inputs and 78 per-pair LLM judge
verdicts and rationales are archived in the offline audit bundle and
verified against Table~\ref{tab:app-pooling}.

\begin{table*}[t]
\centering
\small
\setlength{\tabcolsep}{3pt}
\begin{tabular}{@{}clrrrrrr@{}}
\toprule
& & & & \multicolumn{2}{c}{Consensus} & \multicolumn{2}{c}{Union} \\
\cmidrule(lr){5-6}\cmidrule(l){7-8}
ID & Mode~B combined system & Orig.\ R@1 & Misses & Rescued trials & Adj.\ R@1 & Rescued trials & Adj.\ R@1 \\
\midrule
\texttt{3e} & \Plain{} + Whole-query T2T (1 Q-LLM) & 80.95 & 16 & 1 & 82.14 & 2 & 83.33 \\
\texttt{3f} & \Sym{} + $S{\cup}T$ tags T2T (1 Q-LLM) & 86.90 & 11 & 1 & \textbf{88.10} & 2 & 89.29 \\
\subrule{8}
\texttt{3g} & \Plain{} + Split-query T2T (2* Q-LLM) & 82.14 & 15 & 1 & 83.33 & 2 & 84.52 \\
\texttt{3h} & \Sym{} + $S,T$ tags T2T (2* Q-LLM) & 86.90 & 11 & 0 & 86.90 & 3 & \textbf{90.48} \\
\texttt{3i} & \Asym{} + $S,T$ tags T2T (2* Q-LLM) & \textbf{88.10} & 10 & 0 & \textbf{88.10} & 1 & 89.29 \\
\bottomrule
\end{tabular}
\caption{Post-hoc blind Top-1 pooling sensitivity on Experiment~2
(\texttt{3e}--\texttt{3i}, 84 trials each). Consensus added one distinct query--episode pair judged T1 by both
judges; union added three judged T1 by either judge. Misses and rescued
trials are counts; original and adjusted R@1 are percentages. Bold marks
the highest R@1 under each gold definition.}
\label{tab:app-pooling}
\end{table*}

\section{Additional Sensitivity Analyses}
\label{app:sensitivity}

\paragraph{Experiment~1 sensitivity to retriever choice.}
Table~\ref{tab:app-exp1-retriever} compares unguided \Plain{} and \Sym{}
($S{\oplus}T{\oplus}A{\oplus}R$) across dense-only retrieval, BM25 ($k_1{=}1.2$,
$b{=}0.75$), and equal-weight hybrid RRF ($c{=}60$) on the same 33
Experiment~1 questions and three replicates at 12K and 24K token budgets.
Unguided \Plain{} under dense-only search attains the highest 24K recall
overall (40.13\%), whereas STAR and \Plain{} differ by under 1~pp at
24K under either BM25 ($+0.57$~pp, $p{=}0.814$) or hybrid RRF
($+0.19$~pp, $p{=}0.938$). At 12K, hybrid RRF nominally favors STAR over
hybrid \Plain{} ($+3.32$~pp, bootstrap CI $[+0.12,+6.68]$, exact
sign-flip $p{=}0.065$, non-significant), while hybrid STAR (23.05\%)
still trails dense-only \Plain{} (23.89\%) and guided \Plain{} (24.49\%).
At 4K, recall remains near floor (5.13--7.71\%; across the three
within-retriever STAR vs.\ \Plain{} contrasts, all $p{\ge}0.234$).

\begin{table*}[t]
\centering
\small
\setlength{\tabcolsep}{4pt}
\begin{tabular}{@{}lrrlrrl@{}}
\toprule
 & \multicolumn{3}{c}{\textbf{12K Budget}} & \multicolumn{3}{c}{\textbf{24K Budget}} \\
\cmidrule(lr){2-4}\cmidrule(l){5-7}
Retriever & \Plain{} & STAR & $\Delta$ [95\% CI] ($p$) & \Plain{} & STAR & $\Delta$ [95\% CI] ($p$) \\
\midrule
Dense only & \textbf{23.89} & 21.04 & $-2.85$ [$-6.55, +0.69$] (.149) & \textbf{40.13} & 34.04 & $-6.09$ [$-11.57, -0.69$] (.040) \\
BM25 only & 15.99 & 15.51 & $-0.49$ [$-3.80, +2.96$] (.801) & 22.27 & 22.85 & $+0.57$ [$-3.65, +5.27$] (.814) \\
Hybrid (RRF) & 19.73 & 23.05 & $+3.32$ [$+0.12, +6.68$] (.065) & 33.48 & 33.67 & $+0.19$ [$-4.02, +4.38$] (.938) \\
\bottomrule
\end{tabular}
\caption{Experiment~1 criterion recall (\%) by retriever on the
same 33 questions and three replicates (unguided \Plain{} vs.\ \Sym{}
$S{\oplus}T{\oplus}A{\oplus}R$). $\Delta = \text{STAR} - \text{\Plain{}}$ (pp, computed
before rounding); brackets report question-level 10,000-resample paired
percentile bootstrap 95\% CIs; parentheses report nominal two-sided exact
sign-flip $p$-values (24K dense 3-budget Holm $p{=}0.120$). Bold marks
within-budget maxima across the six reported cells (for reference,
guided \Plain{} dense scores 24.49\% at 12K and 36.31\% at 24K; on the
23 human-audited all-valid questions at 24K, STAR minus unguided
\Plain{} is $-1.38$, $-1.96$, and $+0.27$~pp for dense-only, BM25, and
hybrid retrieval, respectively).}
\label{tab:app-exp1-retriever}
\end{table*}

\paragraph{Experiment~2 frozen-vector pooled-tag diagnostic.}
In Table~\ref{tab:exp2-ablation}A, \emph{Swapped} forbids same-type
matching ($S_q{\to}S_e$, $T_q{\to}T_e$) and \emph{4-Way} forces half of
the score weight onto cross-type pairs. To isolate query-time tag channel
routing from the write-time STAR $S,T$ tag set itself,
Table~\ref{tab:app-pooled-tags} evaluates pooling already-generated STAR
episode tags ($\tags{S_e}\cup\tags{T_e}$), ignoring their type labels
at retrieval and reusing the frozen embeddings. Mode~B tag-only Recall@1
was 84.52\% with equal weight per query field (balanced, $p{=}1.00$ vs.\
routed \texttt{2e}) and 83.33\% with equal weight per query tag (flat).
Pooled tags outperformed matched untyped tags from \Plain{} by
13.10--14.29~pp ($p{\le}0.0168$). Combined with STAR text, pooled tags
achieved 88.10--89.29\% R@1 ($p{\ge}0.797$ vs.\ routed tags). In Mode~A direct query-to-tag matching, routed
\texttt{2c} trends $+8.33$~pp above pooled STAR ($p{=}0.311$), while
pooled STAR still leads matched untyped \Plain{} by $+29.76$~pp
($p{=}0.0023$). Thus, the large Swapped drops indicate non-interchangeable $S/T$ cues,
while Mode~B T2T accuracy is preserved even when generated STAR $S,T$
tags are pooled without hard query-time channel walls (isolating
write-time $A,R$ exclusion from per-field $S$/$T$ extraction remains a
future $S\oplus T$ control). All pooled comparisons in
Table~\ref{tab:app-pooled-tags} are post-hoc and outside the 215 main
All-28 tests.

\begin{table*}[t]
\centering
\small
\setlength{\tabcolsep}{2pt}
\begin{tabular}{@{}llrrll@{}}
\toprule
Setting & Rule over Generated STAR Tags & R@1 & MRR & $\Delta$R@1 routed ($p$) & $\Delta$R@1 \Plain{} ($p$) \\
\midrule
Mode~A tag & Routed (\texttt{2c}: $S_q{\to}\tags{S_e}, T_q{\to}\tags{T_e}$) & 64.29 & .742 & --- & $+38.10$ ($<$.0001; Holm .018) \\
Mode~A tag & Pooled ($\tags{S_e}{\cup}\tags{T_e}$, split $S_q,T_q$) & 55.95 & .673 & $-8.33$ (.311) & $+29.76$ (.0023) \\
\subrule{6}
Mode~B tag & Routed (\texttt{2e}: $\mathrm{T2T}_S+\mathrm{T2T}_T$) & 84.52 & .898 & --- & $+14.29$ (.0200) \\
Mode~B tag & Pooled, bal.\ ($\tags{S_q},\tags{T_q}{\to}\tags{S_e}{\cup}\tags{T_e}$) & 84.52 & .903 & $0.00$ (1.00) & $+14.29$ (.0099) \\
Mode~B tag & Pooled, flat ($\tags{S_q}{\cup}\tags{T_q}{\to}\tags{S_e}{\cup}\tags{T_e}$) & 83.33 & .898 & $-1.19$ (1.00) & $+13.10$ (.0168) \\
\subrule{6}
Mode~B (\texttt{3h}) & \Sym{} + Routed $S,T$ tags & 86.90 & .924 & --- & $+4.76$ (.547) \\
Mode~B comb. & \Sym{} + Pooled (bal.\ / flat) & 89.29 & .933 & $+2.38$ (.797) & $+7.14$ (.188) \\
Mode~B (\texttt{3i}) & \Asym{} + Routed $S,T$ tags & 88.10 & .923 & --- & $+5.95$ (.395) \\
Mode~B comb. & \Asym{} + Pooled (bal.\ / flat) & 88.10 & .922/.921 & $0.00$ (1.00) & $+5.95$ (.250) \\
\bottomrule
\end{tabular}
\caption{Experiment~2 frozen-vector diagnostic comparing typed query-time
tag routing against pooling already-generated STAR tags
($\tags{S_e}\cup\tags{T_e}$) on All-28 (three-replicate mean). Differences are in percentage points.
Balanced
pooling averages $\mathrm{T2T}(\tags{S_q},\tags{S_e}\cup\tags{T_e})$ and
$\mathrm{T2T}(\tags{T_q},\tags{S_e}\cup\tags{T_e})$ equally; flat pooling
computes $\mathrm{T2T}(\tags{S_q}\cup\tags{T_q},\tags{S_e}\cup\tags{T_e})$
(identical R@1 and $p$ in combined rows; MRR .9327/.9325 and .9221/.9215).
Matched \Plain{} baselines use identical split inputs (\texttt{prose\_tag\_sqtq},
\texttt{prose\_tag\_st\_t2t}, and \texttt{3g}); parentheses report
post-hoc nominal two-sided exact sign-flip $p$-values (not part of the
215 main All-28 tests).}
\label{tab:app-pooled-tags}
\end{table*}
\fi
\end{document}